\pdfoutput=1
\documentclass[
    aps,
    pre,
    reprint,
    superscriptaddress,
    nofootinbib,
    longbibliography,
    floatfix
]{revtex4-2}

\usepackage{amsmath,amssymb,bm}

\usepackage{graphicx}
\graphicspath{{figures/}}

\usepackage{booktabs}
\usepackage{placeins}

\usepackage{xcolor}

\usepackage[
    colorlinks=true,
    linkcolor=blue,
    citecolor=blue,
    urlcolor=blue
]{hyperref}

\newcommand{\kb}{k_{\mathrm B}}
\newcommand{\cq}{C_{\mathrm Q}}
\newcommand{\cmu}{C_{\mu}}
\newcommand{\sk}{S_{\mathrm K}}
\newcommand{\Mn}{\mathcal M}
\newcommand{\varop}{\operatorname{Var}}

\newcommand{\Nsz}{\mathrm{N}}

\usepackage{orcidlink}

\begin{document}

\title{Thermodynamic spectroscopy of circular graphene nanostructures}

\author{Francisco J. Peña,\orcidlink{0000-0002-7432-0707}}
\email{francisco.pena@uss.cl}
\affiliation{Facultad de Ingeniería, Universidad San Sebastián, Lago Panguipulli 1390, Puerto Montt, Chile}

\author{Bastian Castorene,\orcidlink{0009-0002-9075-5716}}
\affiliation{Instituto de Física, Pontificia Universidad Católica de Valparaíso, Casilla 4950, 2373223 Valparaíso, Chile}
\affiliation{Departamento de Física, Universidad Técnica Federico Santa María, 2390123 Valparaíso, Chile}

\author{Felipe Mondaca,\orcidlink{0000-0002-2035-7432}}
\affiliation{Facultad de Ingeniería, Universidad San Sebastián, Lago Panguipulli 1390, Puerto Montt, Chile}

\author{César D. Núñez, \orcidlink{0000-0001-8506-2494}}
\affiliation{Instituto de Física, Pontificia Universidad Católica de Valparaíso, Casilla 4950, 2373223 Valparaíso, Chile}

\author{Nicolás Vidal-Silva,\orcidlink{0000-0002-3717-3816}}
\affiliation{Departamento de Ciencias Físicas, Universidad de La Frontera, Casilla 54-D, 291-411 Temuco, Chile}

\author{Patricio Vargas,\orcidlink{0000-0001-9235-9747}}
\affiliation{Departamento de Física, Universidad Técnica Federico Santa María, 2390123 Valparaíso, Chile}

\date{\today}

\begin{abstract}
We develop a unified equilibrium spectroscopy of graphene dots, rings, and antidots in a perpendicular magnetic field. Quantum capacitance, Kelvin thermopower, and fixed-$\mu$ heat capacity probe complementary moments of confined Dirac spectra, distinguishing isolated resonances, multilevel overlap, and confinement gaps from particle--hole compensation. The ring exhibits the widest low-energy depletion, whereas the antidot approaches Landau-like organization. Effective-area normalization permits comparison with finite geometries while retaining the residual antidot-cutoff dependence. An independent atomistic size study supports the continuum dot's confinement-energy scale. Together, these responses provide a noninteracting framework for identifying geometry-dependent spectral signatures.
\end{abstract}

\maketitle


\section{Introduction}
\label{sec:intro}
Quantum capacitance turns electronic compressibility into a spectroscopic observable. Introduced as the finite-density-of-states contribution to the capacitance of a low-dimensional conductor \cite{Luryi1988}, it has become a practical route for resolving discrete states and thermodynamic compressibility in mesoscopic and two-dimensional systems \cite{AshooriEtAl1992,EisensteinEtAl1992}. Graphene is especially favorable for this approach because its density of states varies rapidly near charge neutrality, while an applied perpendicular magnetic field reorganizes the Dirac spectrum into relativistic Landau levels \cite{NovoselovEtAl2005,ZhangEtAl2005,CastroNetoEtAl2009,Goerbig2011}. Building on these spectral features, experimental and theoretical studies have used quantum capacitance to probe the Dirac-point region, density of states, disorder broadening, electron--hole asymmetry, and Landau quantization \cite{FangEtAl2007,XiaEtAl2009,DroscherEtAl2010,PonomarenkoEtAl2010,TakaseEtAl2012,KretininEtAl2013}. Interpreting these spectroscopic signatures requires accounting for interaction, screening, and electrostatic effects, which can further renormalize the compressibility or its relation to the measured device capacitance \cite{AbergelEtAl2011,SkinnerEtAl2013,LozovikEtAl2015,CaridadEtAl2019}. More broadly, related studies of nanoribbons, multilayers, and moir\'e systems illustrate the broader usefulness of capacitance and compressibility as probes of confinement and correlated electronic structure \cite{ShylauEtAl2009,ReiterEtAl2014,ParhizgarEtAl2017,MartinEtAl2010,TomarkenEtAl2019}.

The role of confinement is particularly relevant in circular graphene nanostructures, where boundaries introduce a tunable spectral scale. Quantum dots have been explored as Dirac billiards, single-electron islands, and magnetically controlled confined systems \cite{BerryMondragon1987,PonomarenkoEtAl2008,StampferEtAl2008,MatulisPeeters2008,SchnezEtAl2008,RecherEtAl2009,GuttingerEtAl2009,GrujicEtAl2011,Giavaras2021,LiHe2022}. Rings introduce a second boundary and support Aharonov--Bohm and magnetic-confinement physics \cite{RussoEtAl2008,HuefnerEtAl2009,ZareniaEtAl2010,SmirnovEtAl2012,SmirnovEtAl2014}, whereas antidots realize the complementary problem of an inner boundary embedded in an extended sheet and have been studied in connection with band-gap engineering, localized states, intervalley scattering, weak localization, and ballistic magnetotransport \cite{PedersenEtAl2008,VanevicEtAl2009,FurstEtAl2009,EromsWeiss2009,GiesbersEtAl2012,YagiEtAl2015}. Despite their distinct boundary geometries, these systems admit a unified spectral description: the analytical Dirac formulation of Thomsen and Pedersen places dots, rings, and antidots within a common magnetic radial problem \cite{ThomsenPedersen2017}; more recent work confirms continuing interest in geometry-controlled magnetic spectra and in the quantum capacitance of confined graphene structures \cite{BandeiraEtAl2025,AbareghiSohrabi2026}.

Quantum capacitance thus offers a natural probe of these confinement-dependent spectra. Charge compressibility alone, however, does not capture all the equilibrium information they contain. The entropy per particle and the Kelvin thermopower are sensitive to spectral asymmetry \cite{KuntsevichEtAl2015,PetersonShastry2010}, and thereby extend the long-standing use of thermopower as a probe of discrete spectra and particle--hole structure in mesoscopic and graphene systems \cite{BeenakkerStaring1992,ZuevEtAl2009,WeiEtAl2009,CheckelskyOng2009,HwangEtAl2009}. The connection between thermopower and the differential entropy per particle has also been explored in silicene nanoribbons, where their ratio has been proposed as a probe of the elementary charge within band gaps~\cite{rq83-rwk2}. Taken together, these complementary sensitivities motivate a geometry-resolved thermodynamic spectroscopy in which the charge response, the differential entropy, and thermal fluctuations are used jointly to characterize the same confined magnetic spectrum in dots, rings, and antidots. {This thermodynamic spectroscopy also complements optical and magneto-optical measurements. The latter resolve dipole-allowed energy differences between levels, whereas the former is sensitive to the position and degeneracy of the levels relative to the chemical potential. The relation between the two approaches and their experimental accessibility are discussed in Sec.~\ref{sec:discussion}.}

We implement this program for monolayer graphene with infinite-mass confinement in a perpendicular field. Chemical-potential scans probe the energy-domain structure, magnetic-field scans follow confined levels through a fixed thermal window, and temperature controls spectral resolution. The ring, dot, and ideal antidot realize different balances between confinement and bulk-like magnetic quantization. For the exterior antidot, where the raw extensive responses depend on the represented angular state space, we introduce an effective-area normalization that permits an intensive comparison while retaining the residual cutoff dependence explicitly. Because the quantitative interpretation of the dot ultimately rests on a continuum description, we also introduce an independent atomistic lattice calculation as a finite-size cross-check. The largest lattice flake has an effective radius close to that of the continuum dot, allowing the resonance onset and chemical-potential scale of the quantum capacitance to be compared without requiring a one-to-one correspondence between microscopic edge levels. The thermodynamic framework and its single-orbital benchmarks are established next, before introducing the geometry-specific spectra and their response fingerprints.

\section{Thermodynamic spectroscopy framework}
\label{sec:responses}

To connect the confined magnetic spectra with the charge, entropic, and thermal responses introduced above, we first specify their equilibrium occupations. We treat the electrons as noninteracting and use a grand-canonical description, in which the system can exchange energy and particles with a reservoir at temperature $T$ and chemical potential $\mu$, while the magnetic field $B$ is held fixed. For a given set of valley-resolved single-particle energies $E_{i}(B)$, the occupation probability of each spin state is given by the Fermi--Dirac distribution. Summing these occupations yields the mean particle number,
\begin{equation}
 f_{i}=\frac{1}{\exp[(E_{i}-\mu)/(\kb T)]+1},
 \qquad
 \bar{\mathcal{N}}=g_s\sum_{i} f_{i},
 \label{eq:fermi}
\end{equation}
where $\kb$ is Boltzmann's constant and the index $i$ labels orbital states including their valley degree of freedom. The spin degeneracy $g_s=2$ is explicitly included in $\bar{\mathcal{N}}$, rather than duplicated in the level set.

\subsection{Quantum capacitance and charge fluctuations}

The mean particle number, as defined in Eq.~\eqref{eq:fermi}, serves as the starting point for the charge response. At fixed $T$ and $B$, a change in chemical potential modifies the occupations and hence $\bar{\mathcal{N}}$. The intrinsic quantum capacitance measures this susceptibility,
\begin{equation}
 \cq=e^2\left(\frac{\partial\bar{\mathcal{N}}}{\partial\mu}\right)_{T,B}
 =\frac{e^2g_s}{\kb T}\sum_{i} f_{i}(1-f_{i}).
 \label{eq:CQsum}
\end{equation}
Equivalently, $\cq=e^2\beta\,\varop(\mathcal{N})$ with $\beta=(\kb T)^{-1}$. Here $\varop(\mathcal{N})=\langle \mathcal{N}^2\rangle-\bar{\mathcal{N}}^2$ is the variance of the particle number. Each independent spin state contributes $f_i(1-f_i)$ to this variance, so the quantum capacitance directly measures particle-number fluctuations.

Because the factor $f_i(1-f_i)$ is appreciable only for levels within a few $\kb T$ of $\mu$, Eq.~\eqref{eq:CQsum} shows that $\cq$ probes the spectral weight inside this thermal window. In a gated device it enters in series with the geometric capacitance,
$1/C_{\mathrm{tot}}=1/C_{\mathrm{geom}}+1/\cq$, before interface, contact, and parasitic contributions are included \cite{TakaseEtAl2012,CaridadEtAl2019}. We therefore treat $\cq$ as the intrinsic electronic response rather than as a complete device capacitance.

\subsection{Kelvin thermopower and differential entropy}

Complementary to the intrinsic charge response, the entropy per added particle describes how the equilibrium entropy changes as the system is populated. Its connection to the temperature dependence of the chemical potential follows the Maxwell relation
\begin{equation}
 \left(\frac{\partial S}{\partial\mathcal{N}}\right)_{T,B}
 =-\left(\frac{\partial\mu}{\partial T}\right)_{\mathcal{N},B}.
 \label{eq:Maxwell}
\end{equation}
At fixed $B$, a temperature change redistributes the occupations. Maintaining the same mean particle number, $d\bar{\mathcal{N}}=0$, therefore requires a corresponding adjustment of $\mu$. The associated equilibrium Kelvin thermopower is
\begin{equation}
 \sk
 =-\frac{1}{e}\left(\frac{\partial\mu}{\partial T}\right)_{\bar{\mathcal{N}},B}
 =\frac{1}{e}
 \frac{(\partial\bar{\mathcal{N}}/\partial T)_{\mu,B}}
 {(\partial\bar{\mathcal{N}}/\partial\mu)_{T,B}},
 \label{eq:KelvinJacobian}
\end{equation}
where the denominator is the charge susceptibility entering $\cq$, while the numerator measures the thermal response of $\bar{\mathcal{N}}$ at fixed $\mu$. Evaluating these derivatives using the Fermi--Dirac occupations in Eq.~\eqref{eq:fermi} gives
\begin{equation}
 \sk
 =\frac{\kb}{e}
 \frac{\sum_{i} x_{i} f_{i}(1-f_{i})}
 {\sum_{i} f_{i}(1-f_{i})},
 \qquad
 x_{i}=\frac{E_{i}-\mu}{\kb T}.
 \label{eq:KelvinDiscrete}
\end{equation}
The spin degeneracy cancels from the ratio. Equation~\eqref{eq:KelvinDiscrete} is the equilibrium Kelvin estimate \cite{PetersonShastry2010}; without transmission probabilities, scattering times, or contact geometry it should not be identified with a full transport Seebeck coefficient.

\subsection{Heat capacity at fixed chemical potential}

The quantum capacitance and Kelvin thermopower characterize particle-number fluctuations and the entropy change associated with adding particles, respectively. To complement these responses, we consider how the entropy changes upon heating at fixed chemical potential and magnetic field. The corresponding grand-canonical heat capacity is
\begin{equation}
 \cmu
 =T\left(\frac{\partial S}{\partial T}\right)_{\mu,B},
\end{equation}
which can be evaluated from the same Fermi--Dirac occupations used above. Assuming that the single-particle energies have no explicit temperature dependence, we obtain
\begin{equation}
 \frac{\cmu}{\kb}
 =g_s\sum_{i}x_{i}^2f_{i}(1-f_{i})
 =\frac{\varop(H-\mu\mathcal{N})}{\kb^2T^2}.
 \label{eq:Cmusum}
\end{equation}
We use the term \emph{heat capacity} rather than \emph{specific heat} for the quantity defined in Eq.~\eqref{eq:Cmusum}, which is the total grand-canonical response of the represented spectrum. An areal density, $C_\mu/\mathcal{A}$, is introduced only later when the different geometries are placed on a common intensive scale.

\subsection{Fermi-window moments and single-orbital markers}
\label{subsec:kernels}

The expressions derived above for quantum capacitance, Kelvin thermopower, and heat capacity all involve the same occupation-fluctuation weights $f_i(1-f_i)$, but combine them with different powers of the dimensionless energy offset $x_i$ and different normalizations. These responses can therefore be organized through a common hierarchy of Fermi-window moments, defined as
\begin{equation}
 \Mn_n(\mu,T,B)
 =g_s\sum_{i} x_{i}^n f_{i}(1-f_{i}).
 \label{eq:moments}
\end{equation}
This hierarchy serves as a generator of thermodynamic response functions: its zeroth, first, and second moments determine the charge, entropic, and thermal observables through the combinations
\begin{equation}
 \cq=\frac{e^2}{\kb T}\Mn_0,
 \qquad
 \sk=\frac{\kb}{e}\frac{\Mn_1}{\Mn_0},
 \qquad
 \frac{\cmu}{\kb}=\Mn_2 .
 \label{eq:momentHierarchy}
\end{equation}
Here $\Mn_0$ measures the thermally active spectral weight, $\Mn_1/\Mn_0$ gives the mean dimensionless energy offset of that weight from $\mu$, and $\Mn_2$ weights the active states by the square of this offset. These quantities distinguish spectral weight, asymmetry, and the energy dependence of the thermal response.

The isolated-orbital limit provides quantitative reference scales for interpreting the multilevel spectra. In this limit, $\cq$ is maximal at $E_{i}=\mu$ and the Kelvin numerator changes sign at the same crossing. At resonance,
\begin{equation}
 C_{\mathrm Q,i}^{\max}
 =\frac{e^2g_s}{4\kb T},
 \label{eq:CQsinglemax}
\end{equation}
For $g_s=2$ at $T=5$~K, this gives $C_{\mathrm Q,i}^{\max}\simeq0.1859$~fF, where fF denotes femtofarads ($1~\mathrm{fF}=10^{-15}~\mathrm F$). The heat-capacity contribution instead vanishes at the crossing and develops two maxima determined by
\begin{equation}
 x_*\tanh(x_*/2)=2,
 \qquad
 |E_{i}-\mu|\simeq2.399\kb T.
 \label{eq:Cmupeaks}
\end{equation}
Including the spin degeneracy $g_s=2$, the maximum heat-capacity contribution of one orbital is
\begin{equation}
 \left(\frac{\cmu}{\kb}\right)_{\max}^{\mathrm{one\ orbital}}
 \simeq0.87846.
 \label{eq:CmuSingleScale}
\end{equation}
At $T=5$~K, the corresponding heat-capacity displacement is $1.034$~meV. These benchmark amplitudes and peak displacements are used in Secs.~\ref{subsec:sizeCQ}--\ref{subsec:CmuB} to distinguish isolated resonances from multilevel overlap.

The conceptual sequence used throughout the paper is therefore
\begin{equation}
\begin{aligned}
\text{boundary geometry}
&\longrightarrow E_{i}(B) \\
&\longrightarrow
\{\Mn_0,\Mn_1,\Mn_2\}
\longrightarrow
\{\cq,\sk,\cmu\}.
\end{aligned}
\label{eq:centralmap}
\end{equation}

When applying this framework, the finite dot and ring must be distinguished from the ideal antidot, whose unbounded exterior makes the raw $\cq$ and $\cmu$ depend on the represented state count. In Sec.~\ref{sec:results}, the extensive charge and heat-capacity responses are therefore converted to areal densities. For the antidot, this requires an effective area associated with the angular search domain; the resulting comparison removes the leading extensive contribution without implying strict cutoff independence. The residual cutoff dependence and its implications for the Kelvin ratio are examined in Appendix~\ref{app:antidot}.

\section{Dirac spectrum of circular graphene nanostructures}
\label{sec:spectrum}
The thermodynamic responses established in Sec.~\ref{sec:responses} require the geometry-dependent single-particle energies $E_i(B)$ as input. We now formulate the continuum Dirac problem that supplies these levels for the dot, ring, and antidot, thereby connecting boundary confinement to the Fermi-window moments and their associated observables.
We consider monolayer graphene in the $(x,y)$ plane subjected to a perpendicular magnetic field $\bm{B}=B\hat{\bm{z}}$. Near a Dirac valley, the continuum Hamiltonian is
\begin{equation}
 H=v_{\mathrm F}\bm{\sigma}\cdot\bm{\Pi}+\Delta(r)\sigma_z,
 \label{eq:H}
\end{equation}
where $v_{\mathrm F}\simeq10^6$~m/s, $\bm{\Pi}=\bm{p}+e\bm{A}$, and we use the symmetric gauge
\begin{equation}
 \bm{A}=\frac{B}{2}(-y,x,0).
\end{equation}
The radial mass profile $\Delta(r)$ defines the graphene domain. A ring occupies $R_1<r<R_2$, the dot is obtained in the $R_1\rightarrow0$ limit, and the ideal antidot corresponds to $R_2\rightarrow\infty$ \cite{ThomsenPedersen2017}. We use $R_1=10$~nm and $R_2=20$~nm for the ring, $R_2=20$~nm for the dot, and $R_1=10$~nm for the antidot.

To express the radial problem in dimensionless form, we introduce the scaled radial coordinate $\rho$ and the scaled energy $\epsilon$,
\begin{equation}
 \rho=\frac{r}{\sqrt{2}\ell_B},
 \qquad
 \epsilon=\frac{E}{\hbar\omega_c},
 \label{eq:dimensionless}
\end{equation}
where $\ell_B$ is the magnetic length and $\hbar\omega_c$ is the characteristic magnetic energy scale for Dirac carriers, defined by
\begin{equation}
 \ell_B=\sqrt{\frac{\hbar}{eB}},
 \qquad
 \hbar\omega_c=\frac{\sqrt{2}\hbar v_{\mathrm F}}{\ell_B}.
 \label{eq:magnetic_scales}
\end{equation}
For the $K$ valley and the spinor convention of Ref.~\cite{ThomsenPedersen2017}, the coupled radial Dirac equations in the massless region, $\Delta(r)=0$, read
\begin{align}
 \frac{df}{d\rho}
 &=\left(\frac{m}{\rho}+\rho\right)f-2\epsilon g,
 \label{eq:radialf}\\
 \frac{dg}{d\rho}
 &=2\epsilon f-\left(\frac{m+1}{\rho}+\rho\right)g,
 \label{eq:radialg}
\end{align}
Here $f(\rho)$ and $g(\rho)$ are the radial spinor components, distinct from the Fermi occupations $f_i$ introduced above, and $m=0,\pm1,\pm2,\ldots$ is the angular-momentum quantum number.

\subsection{Boundary conditions and valley structure}
The radial equations determine the allowed energies only after the boundary and regularity conditions appropriate to each geometry are imposed. In the infinite-mass confinement limit, the boundary conditions enforce vanishing normal current and take the form \cite{BerryMondragon1987,ThomsenPedersen2017}
\begin{equation}
 f(R_1)=-g(R_1),
 \qquad
 f(R_2)=g(R_2).
 \label{eq:IMBC}
\end{equation}
For the ring, both conditions apply simultaneously at the inner and outer boundaries. In the dot limit, the inner boundary is replaced by regularity at the origin, while the outer condition remains $f(R_2)=g(R_2)$. For the exterior antidot, the solution must instead satisfy the inner condition $f(R_1)=-g(R_1)$ and remain normalizable at infinity.

Applying the outer boundary condition to the dot solution that is regular at the origin gives the secular equation
\begin{equation}
 \epsilon L_{\epsilon^2}^{-m-1}(\rho_2^2)
 +\rho_2L_{\epsilon^2-1}^{-m}(\rho_2^2)=0,
 \label{eq:dotsecular}
\end{equation}
where $L_a^b$ denotes a generalized Laguerre function and $\rho_2=R_2/(\sqrt{2}\ell_B)$ is the scaled outer radius.

For the antidot, applying the inner boundary condition to the solution normalizable at infinity gives the corresponding secular equation
\begin{equation}
 U(-\epsilon^2,-m,\rho_1^2)
 +\rho_1\epsilon U(1-\epsilon^2,1-m,\rho_1^2)=0,
 \label{eq:antidotsecular}
\end{equation}
where $U(a,b,z)$ denotes the confluent hypergeometric function of the second kind and $\rho_1=R_1/(\sqrt{2}\ell_B)$ is the scaled inner radius \cite{ThomsenPedersen2017}.

The two valleys are connected by the exact relation
\begin{equation}
 E_m^{K'}(B)=-E_{m+1}^{K}(B).
 \label{eq:valleysymmetry}
\end{equation}
We solve for the $ K$-sector and construct $K'$ from Eq.~\eqref{eq:valleysymmetry}. Both valleys are stored explicitly in the thermodynamic level sets. Zeeman splitting is neglected, consistently with the spin-degeneracy convention introduced in Sec.~\ref{sec:responses}. The numerical implementation and branch-continuation protocol are described in Appendix~\ref{app:numerics}.

{Beyond its practical use in constructing the $K'$ sector, Eq.~\eqref{eq:valleysymmetry} has a direct physical consequence: for $B\neq0$, each valley is individually particle--hole asymmetric, and the $K'$ spectrum is the particle--hole mirror image of the $K$ spectrum, shifted by one unit in $m$. For the dot at $B=1$~T, for example, the gap edges of the $K$ valley lie at $-41.98$ and $+52.67$~meV, whereas those of the $K'$ valley lie at $-52.67$ and $+41.98$~meV. Particle--hole symmetry is therefore recovered only in the valley-summed spectrum. Since the Fermi-window moments $\Mn_0$ and $\Mn_2$ are even in $x_i$, whereas $\Mn_1$ is odd, this valley-resolved asymmetry drops out of $\cq$ and $\cmu$ once both valleys are summed, but it governs the structure of the Kelvin response (Sec.~\ref{subsec:KelvinResults} and Appendix~\ref{app:valley}).}

\subsection{Geometry-dependent magnetic spectra}

The pristine-graphene Landau spectrum,
\begin{equation}
 E_N^{\mathrm{LL}}
 =\operatorname{sgn}(N)v_{\mathrm F}\sqrt{2e\hbar B|N|},
 \label{eq:LL}
\end{equation}
provides a useful asymptotic reference for identifying the crossover from boundary-dominated confinement toward magnetic quantization.

\begin{figure}[!htbp]
 \centering
 \includegraphics[width=0.49\textwidth]{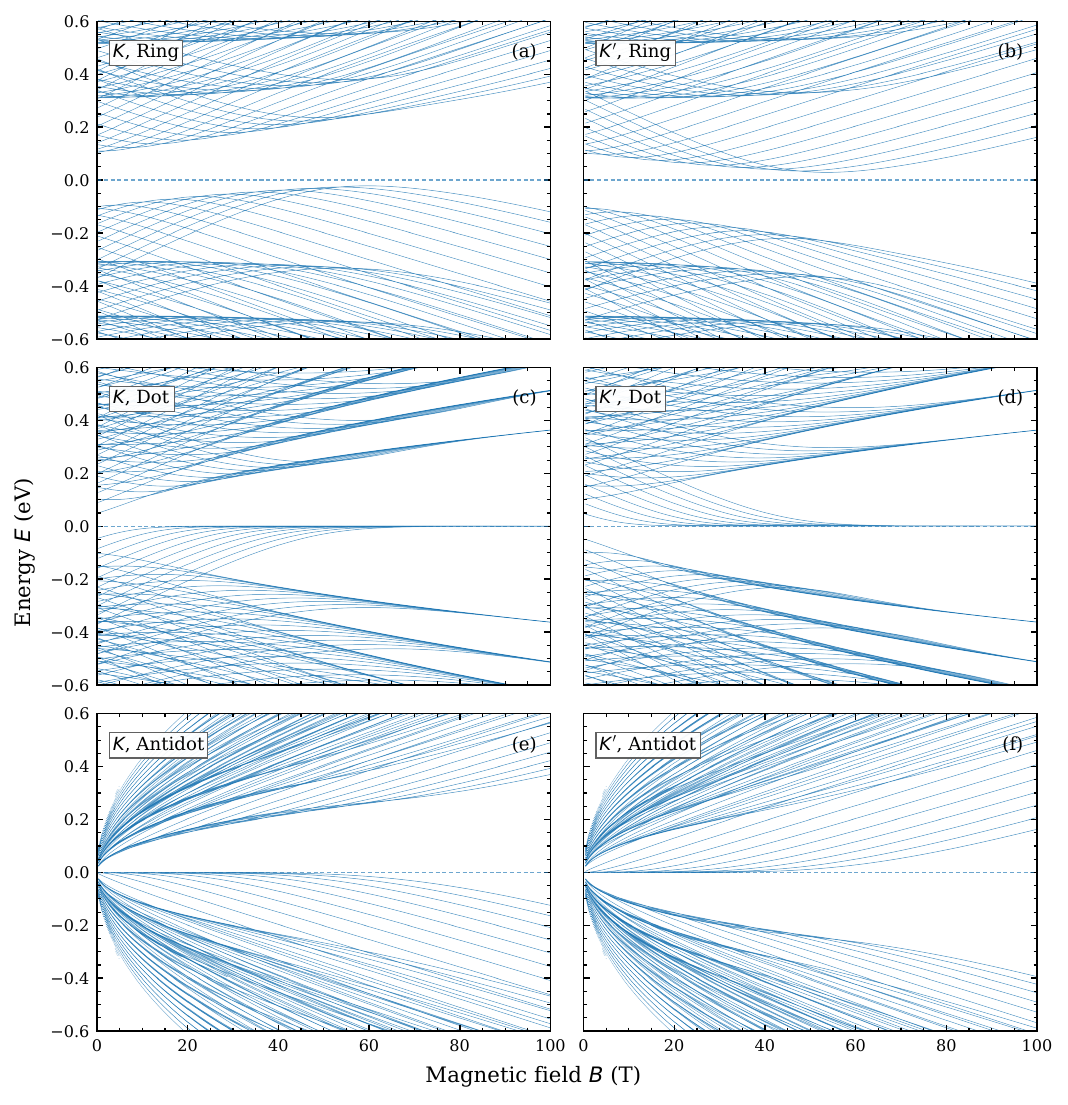}
 \caption{Single-particle energies versus perpendicular magnetic field for (a,b) the ring, (c,d) the dot, and (e,f) the antidot. The left and right columns show the $K$ and $K'$ valleys, respectively. The ring has $R_1=10$~nm and $R_2=20$~nm, the dot has $R_2=20$~nm, and the antidot has $R_1=10$~nm. The displayed branches use $-10\le m\le10$ and $n=\pm1,\ldots,\pm4$ over $0.5\le B\le100$~T, retaining $|E|\le0.6$~eV. This wide-field atlas illustrates the interplay between boundary confinement and magnetic quantization.}
 \label{fig:spectra}
\end{figure}

With the boundary conditions and valley relation specified, Fig.~\ref{fig:spectra} shows how geometry controls the spectral evolution toward the Landau-level organization described above. The ring [Figs.~\ref{fig:spectra}(a,b)] exhibits the widest low-energy depletion, reflecting confinement between two infinite-mass boundaries. Removing the inner boundary gives the dot [Figs.~\ref{fig:spectra}(c,d)], whose denser finite-size branches progressively approach the relativistic Landau-level pattern as the field increases. In contrast, removing the outer boundary gives the antidot [Figs.~\ref{fig:spectra}(e,f)]: its unbounded exterior supports bulk-like magnetic states, while the inner boundary modifies part of the spectrum.

\section{Geometry-dependent response fingerprints}
\label{sec:results}

We now apply the complementary Fermi-window probes of Sec.~\ref{sec:responses} to these production spectra to determine how the confinement and magnetic features appear in the charge, entropic, and thermal responses. An independent atomistic dot calculation, introduced in Sec.~\ref{subsec:sizeCQ}, provides a separate finite-size comparison with the continuum results.

A consistent comparison of response amplitudes across the three geometries requires separating spectral features from the leading extensive scaling with the represented graphene area. We therefore express the extensive thermodynamic responses per unit area and define the quantum-capacitance density as $c_Q=C_Q/\mathcal{A}$. For the finite dot and ring, the normalization follows directly from their physical geometry: $\mathcal{A}_{\rm dot}=\pi R_2^2$ and $\mathcal{A}_{\rm ring}=\pi(R_2^2-R_1^2)$, with $R_1=10$~nm and $R_2=20$~nm.

The ideal antidot requires an effective-area prescription because its graphene domain is unbounded, whereas the numerical spectrum samples only a cutoff-controlled portion of the exterior state space. In the symmetric gauge, the characteristic guiding-center radius of large-angular-momentum magnetic states scales as $r_m\sim\sqrt{2|m|}\,\ell_B$, using the magnetic length defined in Eq.~\eqref{eq:magnetic_scales}. The angular search cutoff $M=|m|_{\max}$ thus sets a characteristic radial scale and motivates the effective exterior area
\begin{equation}
\mathcal{A}_{\rm eff}(B,M)
=
\pi\left[2M\ell_B^2(B)-R_1^2\right].
\label{eq:antidot_area}
\end{equation}
The production antidot calculation uses $M=99$. Equation~\eqref{eq:antidot_area} provides an effective normalization, not a physical outer boundary. Dividing by this area removes the leading extensive state-count contribution and permits comparison with the finite geometries on an intensive basis. The resulting antidot response remains cutoff controlled; its residual dependence on the represented exterior state space is quantified in Appendix~\ref{app:antidot}.

\subsection{Quantum-capacitance spectroscopy in chemical potential}
\label{subsec:CQmu}

\begin{figure}[!htbp]
\centering
\includegraphics[width=\columnwidth]{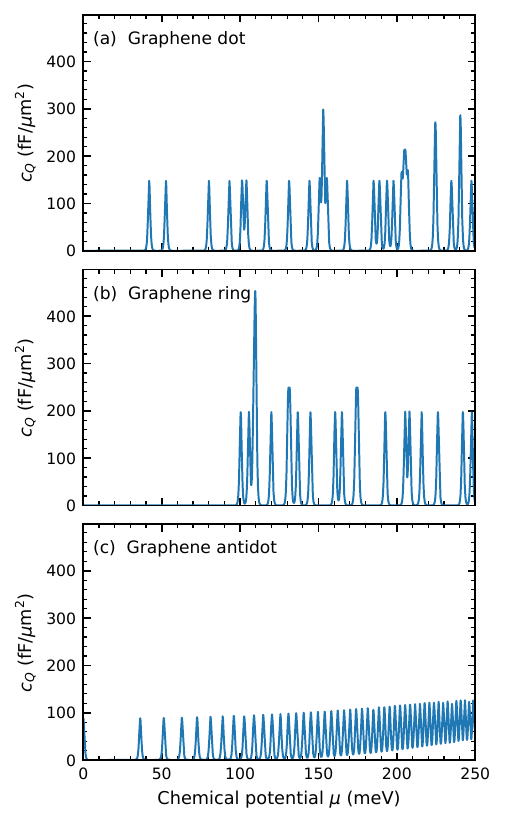}
\caption{Quantum-capacitance density $c_Q=C_Q/\mathcal{A}$ versus chemical potential for the graphene (a) dot, (b) ring, and (c) antidot at $B=1$~T and $T=5$~K. Both valleys are included explicitly, while spin degeneracy is accounted for through $g_s=2$. The dot and ring are normalized by their physical graphene areas, $\mathcal{A}_{\rm dot}=\pi R_2^2$ and $\mathcal{A}_{\rm ring}=\pi(R_2^2-R_1^2)$, respectively. The antidot is normalized by the cutoff-dependent effective area $\mathcal{A}_{\rm eff}=\pi[2|m|_{\max}\ell_B^2-R_1^2]$ with $|m|_{\max}=99$, giving $\mathcal{A}_{\rm eff}\simeq0.4091~\mu{\rm m}^2$ at $B=1$~T. The common intensive scale highlights the distinct spectral organization of the three geometries: the dot shows well-resolved resonances beginning at relatively low $\mu$, the ring exhibits a broad low-$\mu$ suppression followed by sparse sharp resonances near and above $\mu\sim100$~meV, and the antidot develops a much denser sequence whose spacing decreases as $\mu$ increases.}
\label{fig:CQmu}
\end{figure}

At fixed magnetic field, varying the chemical potential provides a direct spectroscopic probe of the single-particle spectrum. Figure~\ref{fig:CQmu} shows the quantum-capacitance density $c_Q(\mu)$ at $B=1$~T for $T=5$~K and $0\leq\mu\leq250$~meV. Area normalization places the three curves on a common intensive scale.

The dot [Fig.~\ref{fig:CQmu}(a)] exhibits a sequence of well-resolved narrow resonances extending over most of the chemical-potential window. The response remains strongly suppressed near charge neutrality, with the first prominent structures appearing at chemical potentials of a few tens of meV. At larger $\mu$, the resonances become more numerous and occasionally form closely spaced groups, indicating that several confined levels contribute within the narrow thermal window selected by the Fermi distribution.

The ring [Fig.~\ref{fig:CQmu}(b)] displays a substantially wider low-$\mu$ interval with essentially vanishing $c_Q$. Its first pronounced resonances occur only near $\mu\simeq100$~meV, after which a comparatively sparse sequence of sharp peaks develops. The contrast between the dot and ring, therefore, provides a direct thermodynamic signature of their distinct confinement-induced low-energy depletions. The ring also reaches the highest peak capacitance density within the displayed interval, with several peaks exceeding the single-orbital density scale, indicating contributions from nearby levels.

The antidot [Fig.~\ref{fig:CQmu}(c)] exhibits a finite response near charge neutrality and a sequence of resonances whose spacing decreases as $\mu$ increases. Above approximately $150$~meV, the interpeak minima remain visibly above zero and the oscillations develop a progressively higher background, unlike the nearly vanishing response between many dot and ring resonances. This behavior reflects increasing overlap of thermally broadened contributions from the dense exterior spectrum.

The onset, spacing, and degree of resonance overlap thus distinguish the boundary geometries even after area normalization.

\subsection{Atomistic finite-size cross-check of the dot quantum capacitance}
\label{subsec:sizeCQ}

We compared two independent descriptions of the graphene dot: the
continuum Dirac model and an atomistic tight-binding calculation
implemented in Kwant~\cite{Groth2014}. In the lattice calculation,
each carbon site contributes one $p_z$ orbital, so that the dimension
of the tight-binding Hamiltonian is determined directly by the number
of atomic sites in the finite flake. The eigenvalues closest to the
Dirac point were computed numerically and subsequently used in the
same Fermi-window expression for the quantum capacitance as in the
continuum calculation.

The atomistic model was constructed to reproduce as closely as
possible the tight-binding system considered by Thomsen and
Pedersen~\cite{ThomsenPedersen2017}. We used the same nearest-neighbor
hopping amplitude, $t=3.033$~eV, and graphene lattice constant,
$a=0.246$~nm, corresponding to a nearest-neighbor C--C distance of
approximately $0.142$~nm, together with zero on-site energy. The
perpendicular magnetic field was introduced through the Peierls
substitution in the symmetric gauge. We considered the same
armchair-terminated hexagonal flake family as in
Ref.~\cite{ThomsenPedersen2017}, positioning the boundary relative to
the underlying honeycomb lattice so as to reproduce the reference
atomistic geometry as closely as possible.

{The armchair edge is chosen for physical rather than geometric reasons. The infinite-mass condition, Eq.~\eqref{eq:IMBC}, yields a spectrum without zero-energy edge states and with a confinement gap that scales as $\hbar v_{\mathrm F}/R$. On the honeycomb lattice, by contrast, zigzag edges support zero-energy edge states, and any boundary that is not purely armchair behaves at low energy as a zigzag edge~\cite{AkhmerovBeenakker2008}. A lattice flake cut along a circle therefore hosts a manifold of near-zero-energy edge states that are absent from the continuum model. Armchair edges, in contrast, are the only edge type free of such states, and they open a confinement gap of the same $\hbar v_{\mathrm F}/R$ form~\cite{GrujicEtAl2011,ZareniaEtAl2011}. Table~\ref{tab:edgetest} (Appendix~\ref{app:numerics}) illustrates this difference. At $B=1$~T, circular lattice cuts with the same area as the $\Nsz=30$ and $50$ hexagons have at least 36 and 60 states, respectively, within 5~meV of $E=0$. The hexagons, by contrast, have no states below 73.5 and 41.4~meV, values within about 5\% of the lowest level of an area-matched infinite-mass dot. This choice comes at a cost, however: the armchair edge mixes the $K$ and $K'$ valleys, and the hexagon has only $C_6$ symmetry, so neither the valley index nor $m$ is conserved in the lattice flake.}

Within this family, {$\Nsz$} denotes a geometric size index specifying the
extent of each hexagonal edge and is distinct from the particle number
$\mathcal{N}$. We considered {$\Nsz=10$, $30$, and $50$}, corresponding to
effective radii ${r_{\Nsz}}\simeq 4.31$, $12.83$, and $21.35$~nm,
respectively. The largest flake therefore permits a nearly size-matched
comparison with the $R_2=20$~nm continuum dot, whereas the smaller
flakes resolve how the spectrum and the quantum-capacitance response
evolve with confinement strength{, an evolution that can be followed
from the confinement regime to Landau quantization in the
magnetic-field spectra of Appendix~\ref{app:latticeLandau}
(Fig.~\ref{fig:latticeLandau})}.

\begin{figure}[!htbp]
    \centering
    \includegraphics[width=\columnwidth]{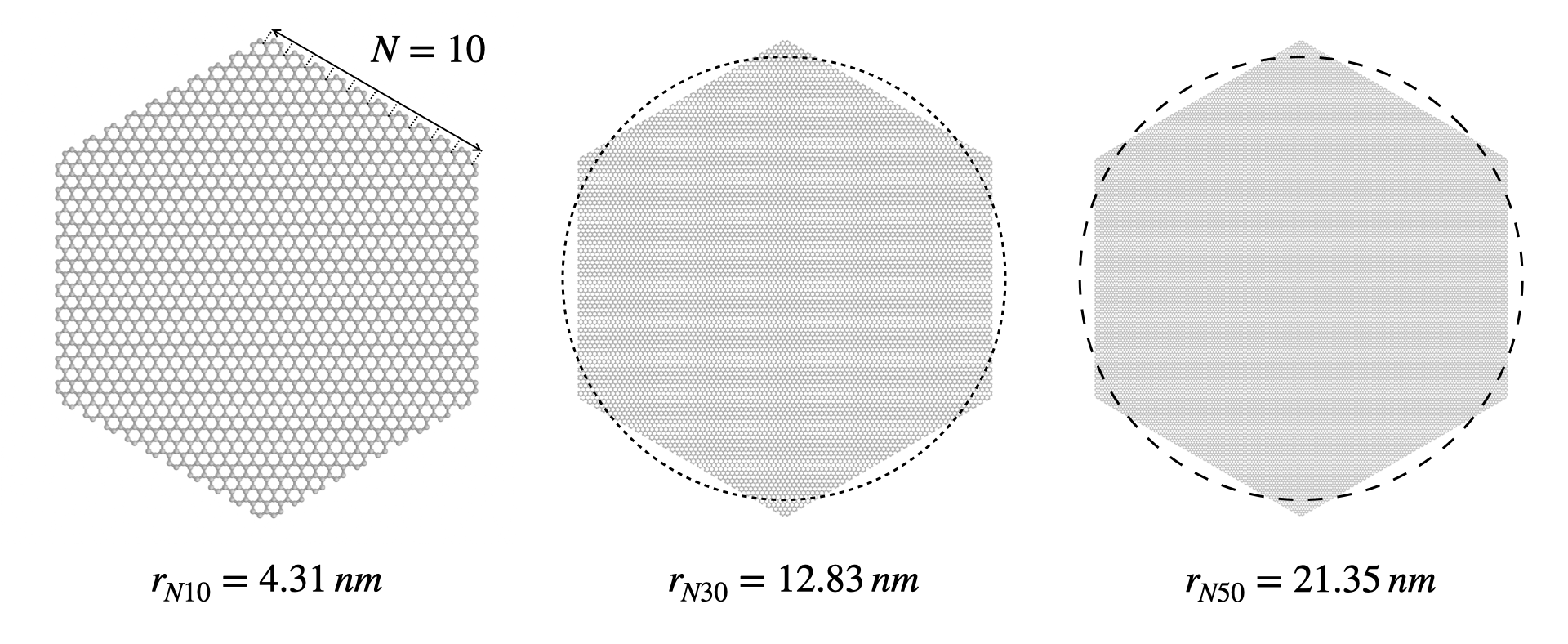}
    \caption{Atomistic graphene dots belonging to the same
    armchair-terminated hexagonal family, with size indices {$\Nsz=10$,
    $30$, and $50$} (left to right), corresponding to effective radii
    ${r_{\Nsz}}\simeq 4.31$, $12.83$, and $21.35$~nm, respectively. The
    {$\Nsz=50$} flake is close in spatial extent to the $R_2=20$~nm
    continuum dot.}
    \label{fig:sizegeom}
\end{figure}

\begin{figure}[!htbp]
    \centering
    \includegraphics[width=\columnwidth]{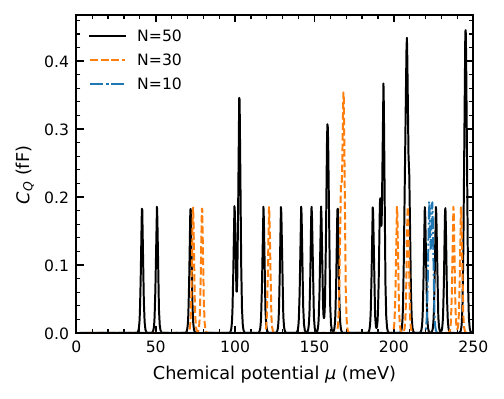}
    \caption{Raw atomistic quantum capacitance $C_Q(\mu)$ in fF for
    {$\Nsz=10$, $30$, and $50$} at $B=1$~T and $T=5$~K over
    $0\leq\mu\leq250$~meV. The smallest dot exhibits a single
    resolved high-energy peak, whereas increasing the flake size
    introduces additional resonances and lowers their onset energies.
    Unlike Fig.~\ref{fig:CQmu}, these curves are not normalized by the
    graphene area.}
    \label{fig:CQsize}
\end{figure}

Figure~\ref{fig:CQsize} shows the evolution of the atomistic quantum
capacitance across this size series under the same magnetic field,
temperature, and chemical-potential window used in
Fig.~\ref{fig:CQmu}(a). The {$\Nsz=10$} dot exhibits a single resolved peak
near $\mu\simeq220$~meV and a strongly suppressed response elsewhere.
Several additional resonances enter the window for {$\Nsz=30$}, whereas
the {$\Nsz=50$} flake develops a much denser sequence beginning near
$40$--$50$~meV. This systematic shift toward lower energies,
accompanied by an increasing resonance density, is consistent with
the reduction of the characteristic confinement-energy scale as the
flake size increases.

The ordinates in Figs.~\ref{fig:CQsize} and \ref{fig:CQmu} represent
different quantities. Figure~\ref{fig:CQsize} displays the raw
capacitance $C_Q$ in fF, whereas Fig.~\ref{fig:CQmu} displays the
areal capacitance density $c_Q=C_Q/\mathcal{A}$ in
${\rm fF}/\mu{\rm m}^2$. Their numerical amplitudes therefore cannot
be compared directly without applying the corresponding area
normalization to the lattice results.

For the nearly size-matched {$\Nsz=50$} flake, the onset of the atomistic
response near $40$--$50$~meV is consistent with the first positive
continuum level at $E\simeq41.98$~meV. Both descriptions also exhibit
an increasingly dense sequence of resonances at larger chemical
potential. The comparison should therefore be understood at the level
of the characteristic confinement-energy scale and the evolution of
the resonance density, rather than as a one-to-one correspondence
between individual eigenstates. Such a correspondence is neither
expected nor required because the hexagonal atomistic boundary and
the circular infinite-mass boundary represent different microscopic
confinement conditions.

The peak amplitudes provide a complementary internal consistency
check. At $T=5$~K, an isolated spin-degenerate orbital contributes at
most
$C_{{\rm Q},i}^{\max}\simeq0.1859$~fF
[Eq.~\eqref{eq:CQsinglemax}]. Atomistic peaks exceeding this value
therefore indicate that more than one orbital contributes within the
thermal window.

Finally, we explicitly verified that the lattice response is not
limited by the number of eigenvalues returned by the eigensolver.
Calculations retaining $N_{\rm levels}=80$, $150$, and $300$
eigenvalues were compared. As a deliberately conservative test, the
thermodynamically relevant spectral window was defined as
\begin{equation*}
E_{\rm th}=|\mu|_{\max}+12\kb T_{\rm test}\simeq0.291~{\rm eV},
\end{equation*}
using $|\mu|_{\max}=250$~meV and $T_{\rm test}=40$~K. This test
temperature is used only to define the convergence window and is
substantially higher than the $T=5$~K temperature employed in
Fig.~\ref{fig:CQsize}. All three eigenvalue calculations contain the
same 28 states within $|E|\leq E_{\rm th}$ {(for the $\Nsz=30$ flake)}, and the resulting
quantum-capacitance curves are numerically indistinguishable. The
maximum relative difference between the $N_{\rm levels}=80$ and
$300$ calculations is of order $10^{-11}\%$. The size evolution
displayed in Fig.~\ref{fig:CQsize} can therefore be attributed to the
change in physical confinement rather than to eigensolver truncation.


\subsection{Quantum-capacitance spectroscopy in magnetic field}
\label{subsec:CQB}

\begin{figure}[!htbp]
    \centering
    \includegraphics[width=\columnwidth]
    {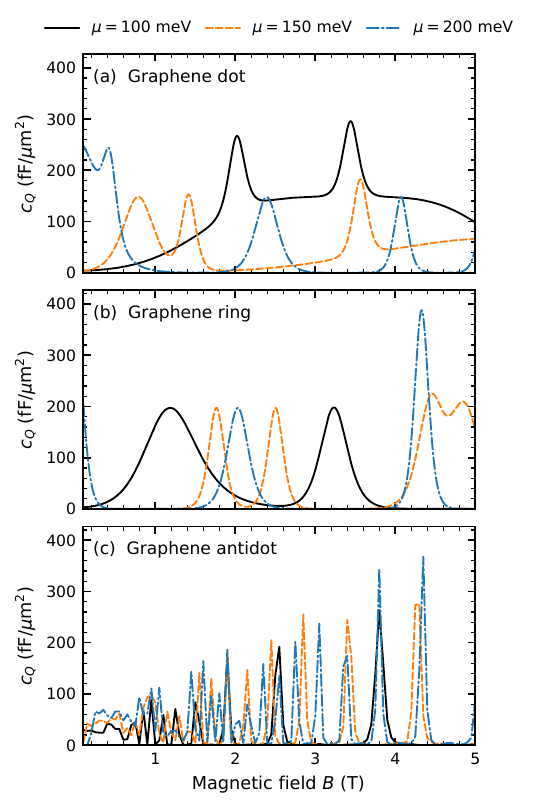}
    \caption{Quantum-capacitance density $c_Q=C_Q/\mathcal{A}$ over $0.1\leq B\leq5$~T at $T=5$~K for $\mu=100$~meV (black solid), $150$~meV (orange dashed), and $200$~meV (blue dash-dotted). The dot and ring are normalized by their fixed geometric areas, whereas the antidot is normalized by the field-dependent effective area $\mathcal{A}_{\rm eff}(B,99)$ given by Eq.~\eqref{eq:antidot_area}. At $T=5$~K, the single-orbital density benchmarks are $147.9~{\rm fF/\mu m^2}$ for the dot and $197.2~{\rm fF/\mu m^2}$ for the ring. The finite geometries use the fine production field grid, while the antidot is sampled at $\Delta B=0.05$~T; lines connecting antidot points are guides to the eye.}
    \label{fig:CQB}
\end{figure}

Having examined the chemical-potential scans and their atomistic size dependence, we return to the continuum spectra to study the complementary magnetic-field response. Here $\mu$ is held fixed while $B$ moves the orbital energies through the thermal window. The single-orbital benchmark used above remains useful, but must now be expressed in the areal units of Fig.~\ref{fig:CQB}: at $T=5$~K, $C_{\mathrm Q,i}^{\max}\simeq0.1859$~fF [Eq.~\eqref{eq:CQsinglemax}] corresponds to $c_{\mathrm Q,i}^{\max}\simeq147.9~{\rm fF/\mu m^2}$ for the dot and $197.2~{\rm fF/\mu m^2}$ for the ring. These reference values distinguish isolated-orbital peaks from multilevel contributions in the finite geometries.

Figure~\ref{fig:CQB} shows the resulting $c_Q(B)$ over $0.1\leq B\leq5$~T for $\mu=100$, $150$, and $200$~meV. The contrast seen in the chemical-potential scans persists: the ring displays the cleanest sequence of separated resonances and weak-response intervals, whereas the dot alternates between narrow peaks and broader multilevel backgrounds. Their field positions shift strongly with $\mu$, as each sweep probes crossings of a different fixed energy within the confined Dirac spectrum.

The ring illustrates the single-orbital diagnostic most clearly. For $\mu=100$~meV, the maxima at $B\simeq1.187$ and $3.233$~T reach approximately $197.2$ and $198.1~{\rm fF/\mu m^2}$, respectively. For $\mu=150$~meV, the resonances near $B\simeq1.764$ and $2.503$~T are likewise close to $197.2~{\rm fF/\mu m^2}$, while the $\mu=200$~meV resonance near $B\simeq2.032$~T occurs on the same characteristic scale. These structures therefore remain consistent with a single spin-degenerate orbital dominating the corresponding thermal window.

In contrast, other ring peaks exceed this benchmark because nearby levels contribute simultaneously. For $\mu=150$~meV, the structures near $B\simeq4.465$ and $4.843$~T reach approximately $224.9$ and $209.6~{\rm fF/\mu m^2}$, respectively. The clearest multilevel feature occurs for $\mu=200$~meV near $B\simeq4.329$~T, where $c_Q\simeq387.9~{\rm fF/\mu m^2}\simeq1.97\,c_{\mathrm Q,i}^{\max}$, consistent with two nearly degenerate valley-resolved orbitals contributing within the same thermal window.

The dot exhibits the same isolated-orbital versus multilevel distinction, but with more frequent overlap. Its largest response reaches approximately $296~{\rm fF/\mu m^2}$, close to twice the single-orbital reference value. Broader structures, particularly for $\mu=100$~meV, indicate that nearby branches remain thermally active over a finite range of fields. Together with the ring results, this behavior extends the confinement-dependent contrast of Fig.~\ref{fig:CQmu} from energy scans to magnetic-field scans.

The antidot extends this progression toward a denser spectrum, with many exterior angular-momentum channels contributing within the thermal window. Its field dependence must also be read in light of the normalization introduced in Eq.~\eqref{eq:antidot_area}: unlike the fixed dot and ring areas, $\mathcal{A}_{\rm eff}$ increases toward low fields, as $\ell_B^2 \propto B^{-1}$. The large low-field accumulation of exterior states thus yields only a moderate areal response, while intermediate- and higher-field structures become comparable in magnitude to those of the finite geometries. The dense resonance pattern remains visible despite this change in relative amplitudes.

To interpret the field positions of these antidot structures, we compare them with the bulk crossing fields associated with Landau quantization in pristine graphene,
\begin{equation}
B_N(\mu)=\frac{\mu^2}{2e\hbar v_{\mathrm F}^{\,2}|N|}.
\label{eq:BN}
\end{equation}
For $\mu=100$~meV, this gives $B_4\simeq1.90$~T, $B_3\simeq2.53$~T, and $B_2\simeq3.80$~T. Pronounced antidot structures remain visible near $1.90$, $2.55$, and $3.80$~T in the normalized response. The small difference between $B_3\simeq2.53$~T and the calculated feature near $2.55$~T is within the $\Delta B=0.05$~T field resolution of the antidot database. Their persistence after area normalization supports the interpretation that the exterior spectrum progressively approaches bulk-like Landau organization while retaining the reconstruction induced by the inner boundary.

This comparison also identifies the relevant competing length scales. Between $1$ and $5$~T, $\ell_B$ decreases from approximately $25.7$ to $11.5$~nm, approaching the antidot hole radius $R_1=10$~nm and spanning the confinement scales of the finite dot and ring. Magnetic localization and boundary confinement therefore provide a common basis for interpreting the geometry-dependent positions and overlap of the resonances. Having characterized this thermally active spectral weight through capacitance, we next examine its complementary energy weighting through the heat capacity.

\subsection{Heat-capacity spectroscopy in chemical potential}
\label{subsec:Cmumu}

\begin{figure}[!htbp]
    \centering
    \includegraphics[width=\columnwidth]{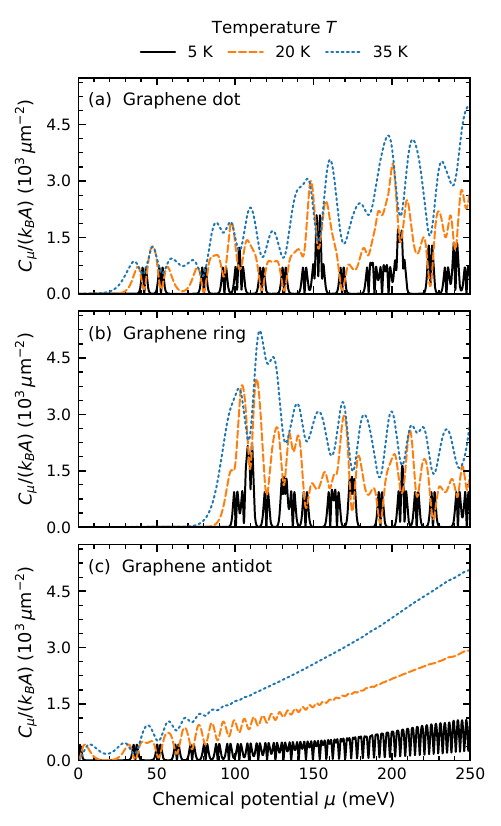}
    \caption{Area-normalized grand-canonical heat capacity $\cmu/(\kb\mathcal{A})$ versus chemical potential for the (a) dot, (b) ring, and (c) antidot at $B=1$~T and $T=5$, 20, and 35~K. The vertical scale is in $10^3~\mu{\rm m}^{-2}$. The finite geometries use their physical areas; the antidot uses $\mathcal{A}_{\rm eff}(1~{\rm T},99)\simeq0.4091~\mu{\rm m}^2$. Heating broadens and merges the thermal structures, while the ring retains the widest low-energy depletion.}
    \label{fig:Cmumu}
\end{figure}

The capacitance results characterize the spectral weight within the Fermi window; the heat capacity complements them by weighting that same spectrum with the squared energy offset from $\mu$ [Eq.~\eqref{eq:momentHierarchy}]. Figure~\ref{fig:Cmumu} shows $\cmu/(\kb\mathcal{A})$ at $B=1$~T for $T=5$, 20, and 35~K, using the same production spectra as Fig.~\ref{fig:CQmu}. At this fixed field, the normalization areas are independent of $\mu$ and $T$, so they rescale the responses without changing their spectral structure. Increasing temperature broadens the range of thermally active energies and promotes multilevel overlap.

For the dot [Fig.~\ref{fig:Cmumu}(a)], the $5$-K response resolves individual or weakly overlapping confined-level structures. Neighboring contributions broaden and merge at $20$~K, producing a smoother envelope at $35$~K, particularly at large $\mu$. The isolated-orbital maximum in Eq.~\eqref{eq:CmuSingleScale} equals $0.699\times10^3~\mu{\rm m}^{-2}$ when divided by the dot area. Responses substantially above this reference value therefore require contributions from multiple orbitals.

The ring [Fig.~\ref{fig:Cmumu}(b)] retains the broadest low-$\mu$ suppression, the thermal counterpart of the confinement-induced depletion in Fig.~\ref{fig:CQmu}(b). Heating shifts the apparent onset toward lower $\mu$ because the thermal kernel samples more distant states, not because the underlying gap closes. Several low-temperature structures remain close to the ring's isolated-orbital density scale, $0.932\times10^3~\mu{\rm m}^{-2}$, whereas the broader high-temperature response reflects increasing overlap.

In contrast, the antidot [Fig.~\ref{fig:Cmumu}(c)] already exhibits a dense sequence of structures at $5$~K. Heating merges them into a smoother envelope that rises with $\mu$. At $35$~K, all three geometries reach upper response scales of order $5\times10^3~\mu{\rm m}^{-2}$, but retain distinct spectral patterns: the ring has the strongest low-energy depletion, the dot a denser finite-size spectrum, and the antidot the smoothest high-$\mu$ background. The residual cutoff dependence of the normalized antidot amplitude is quantified in Appendix~\ref{app:antidot}.

\subsection{Heat-capacity spectroscopy in magnetic field}
\label{subsec:CmuB}

\begin{figure}[!htbp]
    \centering
    \includegraphics[width=\columnwidth]{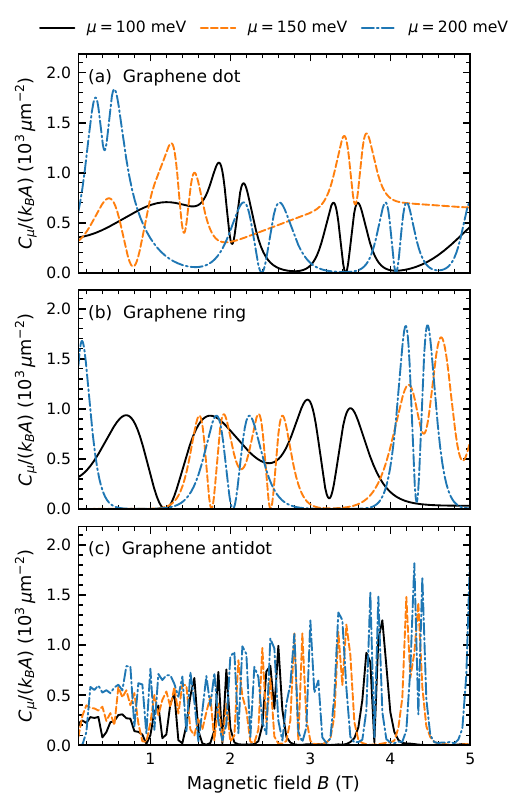}
    \caption{Area-normalized grand-canonical heat capacity $\cmu/(\kb\mathcal{A})$ for the (a) dot, (b) ring, and (c) antidot over $0.1\leq B\leq5$~T at $T=5$~K, for $\mu=100$~meV (black solid), $150$~meV (orange dashed), and $200$~meV (blue dash-dotted). The vertical scale is in $10^3~\mu{\rm m}^{-2}$. The dot and ring use fixed geometric areas, with isolated-orbital reference values of $0.699\times10^3$ and $0.932\times10^3~\mu{\rm m}^{-2}$, respectively; the antidot uses $\mathcal{A}_{\rm eff}(B,99)$ [Eq.~\eqref{eq:antidot_area}]. The finite geometries use the fine production field grid. Antidot points are separated by $\Delta B=0.05$~T and connected as guides to the eye.}
    \label{fig:CmuB}
\end{figure}

The complementary field scans in Fig.~\ref{fig:CmuB} probe the same crossing sequence as the capacitance scans of Fig.~\ref{fig:CQB}, but with a different single-orbital signature. At $T=5$~K, an isolated orbital contributes zero heat capacity at $E_i=\mu$ and produces two maxima at $|E_i-\mu|\simeq2.399\kb T=1.034$~meV [Eq.~\eqref{eq:Cmupeaks}]. The corresponding areal reference values are those established above for the dot and ring. Neighboring orbitals can nevertheless keep the total response finite at an individual crossing.

For the dot [Fig.~\ref{fig:CmuB}(a)], structures near the isolated-orbital scale alternate with larger multilevel features. The $\mu=100$~meV curve has several peaks of order $(0.7$--$1.1)\times10^3~\mu{\rm m}^{-2}$, while the responses for $\mu=150$ and $200$~meV reach approximately $1.4\times10^3$ and $1.8\times10^3~\mu{\rm m}^{-2}$, respectively. Their excess above the single-orbital reference identifies overlapping contributions, consistent with the multilevel backgrounds found in the magnetocapacitance. The strong low-field response at $\mu=200$~meV reflects the larger number of thermally accessible levels in that spectral region.

The ring [Fig.~\ref{fig:CmuB}(b)] resolves the isolated-orbital structure more clearly. For $\mu=100$~meV, features near $B\simeq0.70$ and $1.75$~T reach approximately $0.93\times10^3~\mu{\rm m}^{-2}$, close to the single-orbital reference. Peaks approaching $(1.7$--$1.8)\times10^3~\mu{\rm m}^{-2}$ at higher chemical potentials instead indicate overlap. The intervening weak-response intervals reflect little weight in the heat-capacity kernel at the selected $\mu$; they should not be identified with the neutrality gap discussed in Fig.~\ref{fig:Cmumu}.

The antidot [Fig.~\ref{fig:CmuB}(c)] again has a denser response. As in the magnetocapacitance, the field-dependent area $\mathcal{A}_{\rm eff}(B,99)$ suppresses the large raw low-field amplitudes, while groups of exterior levels generate more prominent areal structures at higher fields. This normalization also makes the isolated-orbital areal-scale field-dependent: it is the value in Eq.~\eqref{eq:CmuSingleScale} divided by $\mathcal{A}_{\rm eff}(B,99)$, rather than a constant benchmark. We therefore emphasize the positions, clustering, and evolution of the antidot structures, reserving the fixed single-orbital density benchmarks for the finite geometries.

To assess whether the field grid resolves the two thermal maxima, consider a locally Landau-like orbital with $E\propto\sqrt{B}$. Linearizing around its crossing field $B^\ast$ gives the displacement of either maximum from the crossing,
\begin{equation}
\delta B \simeq \frac{2B^\ast(2.399\kb T)}{\mu}.
\label{eq:deltaBlandau}
\end{equation}
At comparable $B^\ast$, this displacement decreases with increasing $\mu$; it does not imply a universal $1/\mu$ scaling across branches, since $B^\ast$ also depends on the orbital and chemical potential. For the antidot, the smooth factor $1/\mathcal{A}_{\rm eff}(B,99)$ can additionally shift the apparent maxima of broad structures without changing the underlying crossing fields. Together with the $\Delta B=0.05$~T mesh, these effects limit quantitative assignments of thermally split doublets at the highest chemical potentials.

\subsection{Kelvin thermopower and spectral asymmetry}
\label{subsec:KelvinResults}

\begin{figure}[!htbp]
 \centering
 \includegraphics[width=\columnwidth]{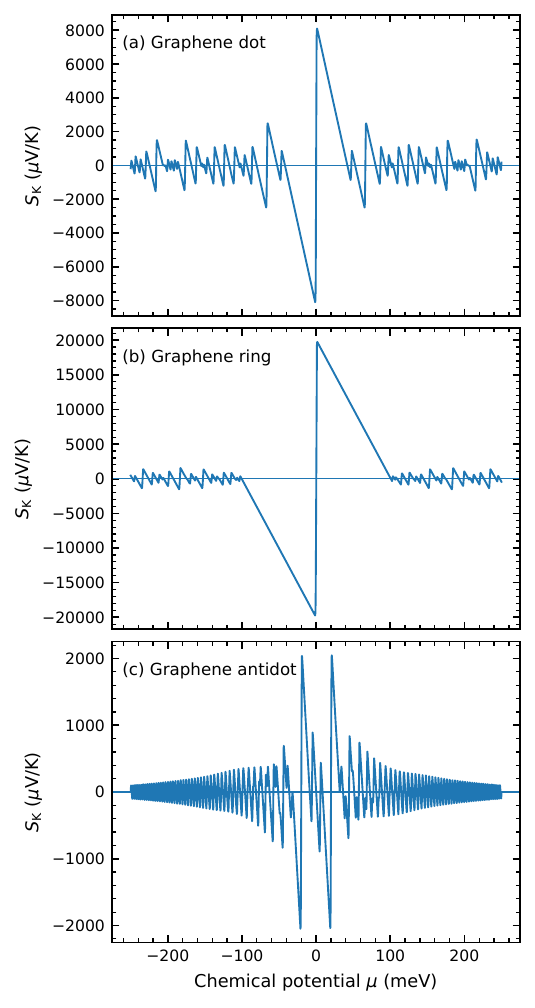}
 \caption{Kelvin thermopower $\sk=-(1/e)(\partial\mu/\partial T)_{\bar{\mathcal{N}},B}$ for the (a) dot, (b) ring, and (c) antidot at $B=1$~T and $T=5$~K. Particle--hole symmetry gives $\sk(-\mu)=-\sk(\mu)$. The nearly linear dot and ring branches reflect confinement gaps and occur where the charge response is exponentially suppressed. The antidot instead exhibits a dense near-zero-energy manifold and alternating Kelvin features associated with local spectral intervals.}
 \label{fig:Kelvin}
\end{figure}

The charge and heat-capacity responses measure even moments of the Fermi-window weight; the Kelvin ratio completes this description by probing its asymmetry about $\mu$ [Eq.~\eqref{eq:momentHierarchy}]. Figure~\ref{fig:Kelvin} shows $\sk$ over $-250\le\mu\le250$~meV at $B=1$~T and $T=5$~K. The retained $K+K'$ spectrum is particle--hole symmetric to numerical accuracy, yielding $\sk(-\mu)=-\sk(\mu)$ and $\sk(0)=0$. Unlike the extensive responses, this ratio requires no area normalization.

For the finite geometries, the Kelvin branches connect directly to the depletion regions identified in the charge and thermal scans. The closest levels to neutrality lie at $E=\pm41.9845$~meV for the dot and $\pm100.3809$~meV for the ring, corresponding to gaps of approximately $83.97$ and $200.76$~meV. Within each gap, away from the narrow compensation region around $\mu=0$, the nearest edge dominates the Fermi window and Eq.~\eqref{eq:KelvinDiscrete} reduces to
\begin{equation}
 \sk\simeq\frac{E_{\rm edge}-\mu}{eT}.
 \label{eq:KelvinGapLimit}
\end{equation}
At $T=5$~K, the resulting slope is
\begin{equation}
 \frac{d\sk}{d\mu}\simeq
 -200~\frac{\mu\mathrm{V/K}}{\mathrm{meV}},
 \label{eq:KelvinGapSlope}
\end{equation}
consistent with the nearly linear branches in both geometries. The larger ring gap also gives the larger maximum: $|\sk|\simeq19.738$~mV/K, compared with $8.097$~mV/K for the dot.

{The cancellation $\sk(0)=0$ noted above, however, is not a property of either valley separately; it emerges only after the valley sum. Figure~\ref{fig:valley} (Appendix~\ref{app:valley}) resolves the Kelvin response into the contributions that each valley would produce on its own. As a consequence of Eq.~\eqref{eq:valleysymmetry}, each valley yields a sizable Kelvin signal inside the gap, $\sk^{K}(0)=-\sk^{K'}(0)\simeq-8.40$~mV/K for the dot and $-20.08$~mV/K for the ring. Moreover, the single-valley signal changes sign not at $\mu=0$ but at the midpoint of its own asymmetric gap, located at $\mu=\pm5.34$~meV for the dot and $\pm2.61$~meV for the ring. The vanishing of the total $\sk$ at neutrality therefore reflects a compensation between valleys: within the gap, the electron-side branch is supplied by the $K'$ edge level and the hole-side branch by the $K$ edge level, and reversing the field interchanges these roles. Any perturbation that breaks the $K/K'$ balance, such as a sublattice-staggered mass or a field-induced valley splitting~\cite{RecherEtAl2009}, would shift this compensation point, so that $\sk(\mu)$ would no longer be odd in $\mu$; by the same mechanism, $\cq$ would lose its $\mu\to-\mu$ symmetry.}

These large Kelvin values do not signal large spectral weight or enhanced transport. At the branch extrema, the raw quantum capacitance is only about $7.3\times10^{-42}$~fF for the dot and $1.4\times10^{-100}$~fF for the ring. By contrast, at their first positive orbital resonances, the numerical $\mu$ grid yields a near-zero Kelvin response and a raw capacitance close to the isolated-orbital scale [Eq.~\eqref{eq:CQsinglemax}]. The two observables thus distinguish a strongly asymmetric but depleted thermal window from a populated, locally compensated one.

The antidot provides the complementary neutrality limit. Its production spectrum contains 195 orbitals before spin, rather than a confinement gap, within $|E|<1$~meV. Here $\sk(0)=0$ reflects electron--hole compensation with substantial spectral weight: the raw capacitance is approximately $36.09$~fF for the full $|m|\le99$ state space. A vanishing Kelvin response alone therefore cannot identify a gap; its interpretation requires the accompanying charge response.

Away from neutrality, the antidot develops alternating Kelvin features that become more closely spaced as the spectrum grows denser. The strongest, $|\sk|\simeq2.048$~mV/K, near $|\mu|\simeq21.1$~meV, corresponds, on the positive-energy side, to the interval between levels near $8.685$ and $31.512$~meV. Its value changes only from $2045.97$ to $2048.34~\mu$V/K between angular cutoffs $|m|_{\max}=20$ and 99, while the raw $\cq(0)$ changes from $6.71$ to $36.09$~fF. As detailed in Appendix~\ref{app:antidot}, this comparison supports reduced sensitivity to state counting, not strict cutoff independence, particularly where the charge susceptibility is exponentially small.

\section{Discussion}
\label{sec:discussion}

Taken together, the results show why a single response curve is insufficient to characterize the confined spectrum. A small heat capacity can accompany either a depleted thermal window or an orbital crossing, while a vanishing Kelvin response can occur both inside a symmetric gap and in a populated, particle--hole-compensated window. The accompanying quantum capacitance resolves these ambiguities. The common moment representation and single-orbital reference scales thus turn the three observables into a joint diagnostic of spectral depletion, compensation, and multilevel overlap, rather than three independent measures of resonance strength.

The chemical-potential, field, and temperature scans establish complementary aspects of this diagnostic. Chemical-potential scans reveal the confinement-dependent onset and spacing of levels, field scans follow their motion through a fixed thermal window, and temperature scans test when individual contributions cease to be resolved. Across these protocols, the ring favors separated structures and the widest low-energy depletion, the dot exhibits more frequent finite-level overlap, and the antidot approaches a dense, Landau-like organization. Thermal broadening can obscure these distinctions and shift apparent response onsets without closing the underlying confinement gaps. The relevant comparison is therefore between spectral patterns at a specified thermal resolution, not peak heights alone.

For the exterior antidot, this interpretation also requires separating spectral information from the count of represented states. The effective-area prescription permits an areal comparison with the finite geometries, but the residual cutoff dependence in Appendix~\ref{app:antidot} limits conclusions about absolute amplitudes, particularly at large chemical potential. The persistence of structures near the bulk Landau reference fields and the relative stability of the dominant Kelvin feature provide stronger evidence for the spectral interpretation than amplitude collapse alone. Neither area normalization nor this relative stability establishes strict cutoff convergence. Likewise, the coarse antidot field mesh supports identification of the overall resonance pattern, but not quantitative resolution of every thermal doublet.

The atomistic dot calculation addresses a different limitation: the use of a continuum boundary to describe a finite lattice. Increasing the flake size brings additional resonances into the same energy window, and the nearly size-matched largest flake aligns with the continuum-onset scale and a denser, higher-energy response. This agreement supports the characteristic confinement scale without requiring identical microscopic edge states. It does not constitute level-by-level validation, nor does it establish agreement of capacitance densities, since the lattice results are reported without area normalization.

{Beyond these model-specific checks, the present responses differ structurally from optical probes. Within the same noninteracting description, the optical conductivity $\mathrm{Re}\,\sigma_{xx}(\omega)\propto\omega^{-1}\sum_{ij}(f_i-f_j)|\langle i|\hat v_x|j\rangle|^2\delta(\hbar\omega-E_j+E_i)$ is a two-level response: it resolves dipole-allowed energy differences and is constrained by selection rules ($\Delta m=\pm1$ within a valley for circular confinement) and by Pauli blocking~\cite{GrujicEtAl2011,ZhangChangPeeters2008,SadowskiEtAl2006,JiangEtAl2007}. The Fermi-window moments, by contrast, locate all levels relative to $\mu$ independently of matrix elements, count their degeneracy through the single-orbital benchmarks, and, through $\Mn_1$, encode a spectral asymmetry that has no optical counterpart. The dot at $B=1$~T illustrates this difference. Its thermodynamic gap of 83.97~meV connects a $K$ level with a $K'$ level and is therefore optically inactive in the continuum model, whereas the lowest intravalley $\Delta m=\pm1$ transitions appear only at about 94.7~meV.}

{Each of the three responses is experimentally accessible. The quantum capacitance $\cq$ can be obtained from capacitance and compressibility measurements~\cite{AshooriEtAl1992,XiaEtAl2009,DroscherEtAl2010,PonomarenkoEtAl2010,TakaseEtAl2012,KretininEtAl2013,MartinEtAl2010}; the Kelvin coefficient $\sk=-(1/e)(\partial\mu/\partial T)_{\bar{\mathcal{N}},B}$ from entropy-per-particle measurements based on the Maxwell relation~\eqref{eq:Maxwell}~\cite{KuntsevichEtAl2015,HartmanEtAl2018,ChildEtAl2022}; and the electronic heat capacity of graphene from noise thermometry and calorimetry~\cite{FongSchwab2012,AamirEtAl2021}. Circular graphene resonators~\cite{GhahariEtAl2017} and antidot lattices~\cite{PedersenEtAl2008,EromsWeiss2009,GiesbersEtAl2012,YagiEtAl2015} are natural candidate platforms, the latter offering many nominally identical antidots and hence larger absolute signals. For isolated nanometer-scale dots, charging energies and screening effects add to the measured level spacings, so the present predictions are most directly comparable with strongly screened or spatially extended geometries.}

These conclusions apply to the noninteracting equilibrium model and the numerical ranges examined here. Edge structure and disorder, finite barriers, electrostatic and interaction effects, and spin-dependent splittings remain outside its scope, as do contacts and transport scattering. Their effects on the predicted spectral signatures require separate assessment; the present calculations do not establish robustness against those perturbations. In particular, the large Kelvin branches in depleted windows diagnose the asymmetry of a weak thermal tail, not enhanced conductance or thermoelectric efficiency. The framework provides a baseline for such extensions by identifying which combinations of equilibrium responses distinguish the model's spectral mechanisms.


\section{Conclusions}
\label{sec:conclusions}

We have established a unified equilibrium framework that relates the magnetic spectra of graphene dots, rings, and antidots to complementary charge, entropic, and thermal responses. Their joint interpretation distinguishes isolated orbital crossings, multilevel overlap, confinement-induced depletion, and particle--hole compensation. The principal outcome is a set of thermodynamic diagnostics that connects boundary geometry to observable spectral structure, with temperature setting the resolution of that structure.

The calculations identify distinct confinement-dependent response patterns and a crossover toward Landau-like organization in the antidot. Effective-area normalization enables comparison with finite geometries while explicitly retaining the antidot's residual cutoff dependence. {The valley-resolved analysis further shows that $\sk(0)=0$ in the finite geometries results from compensation between the mutually mirrored $K$ and $K'$ spectra, which suggests the Kelvin response as a thermodynamic probe of valley asymmetry.} Independently, the atomistic dot size series supports the continuum confinement-energy scale{, and its magnetic spectra follow the continuum dot over the field range of the thermodynamic calculations}. Together, these results establish the scope of the formalism as a noninteracting baseline for geometry-resolved thermodynamic spectroscopy.

The next step is to determine how these diagnostics evolve when realistic boundaries, disorder, and self-consistent electrostatics reshape the spectrum, and how the response framework must be extended to include interaction-driven charge and entropy correlations. A finite exterior geometry would also permit direct comparison with the effective-area treatment of the antidot. Extending the analysis to higher temperatures will also require assessing electron--phonon coupling, which may become non-negligible beyond the purely electronic description adopted here. Finally, coupling the equilibrium analysis to an explicit transport calculation would test when Kelvin features track the measured Seebeck response and when contact and scattering effects lead to different signatures. These extensions would connect the present spectral diagnostics to experimentally accessible device responses.

{{\begin{acknowledgments}
F.J.P., B.C., P.V., and N.V.-S. acknowledge support from FONDECYT (Chile) under Grant No.~1250173. F.J.P., B.C., and P.V. acknowledge funding from FONDECYT Regular Grant No.~1240582. P.V. acknowledges CEDENNA under ANID Grant No.~CIA250002. F.M. acknowledges funding from FONDECYT Iniciaci\'on Grant No.~11240822. N.V.-S. acknowledges funding from FONDECYT Regular Grant No.~1250364. B.C. acknowledges support from PUCV and from the Programa de Incentivo a la Iniciación Científica (PIIC), Grant No. 005/2026, of the Dirección de Postgrado at UTFSM. B.C. also acknowledges financial support from the Agencia Nacional de Investigaci\'on y Desarrollo (ANID), Chile, through the National Doctoral Scholarship and the Complementary Benefits for Operational Expenses [Grant/Folio No.~21250015].
\end{acknowledgments}}}

{{\section*{Data availability}

 The data that support the findings of this article are openly available \cite{Zenodo}, embargo periods may apply. }}

{{\section*{Conflict of Interest}
The authors declare no conﬂicts of interest.}}

{{\section*{AI Use Disclosure}
All ideas, analyses, and results presented in this work are original and were developed by the authors. Generative AI tools were used only after the analysis and discussion had been written, and solely to improve the presentation of the manuscript. Specifically, the authors used ChatGPT Sol 5.6 (GPT-5.6; OpenAI) and Claude Opus 5.5 (Anthropic) to improve the grammar, clarity, cohesion, and style of the text, as the authors are not native English speakers; to improve the notation and presentation of the analytical expressions; and to improve the readability and documentation of the publicly released auxiliary numerical code. The authors critically reviewed and edited all AI-assisted output and independently verified all derivations and numerical procedures. The authors take full responsibility for the content and accuracy of the manuscript.}}

\appendix
\section{Numerical implementation and state-space protocol}
\label{app:numerics}

The numerical protocol is organized so that the spectral visualization, the continuum thermodynamic state counting, and the independent lattice cross-check remain conceptually and computationally distinct. The wide-field atlas in Fig.~\ref{fig:spectra} is used to display branch organization. The continuum response figures, Figs.~\ref{fig:CQmu}, \ref{fig:CQB}, \ref{fig:Cmumu}, \ref{fig:CmuB}, and \ref{fig:Kelvin}, are evaluated from independent energy-resolved Dirac production databases, whereas Figs.~\ref{fig:sizegeom} and \ref{fig:CQsize} come from the separate atomistic dot calculation. No continuum thermodynamic response reported in this work uses a field larger than $5$~T.

\subsection{Root construction, valley bookkeeping, and energy windows}

For the dot and ring, the coupled radial equations, Eqs.~\eqref{eq:radialf} and \eqref{eq:radialg}, are integrated directly and the appropriate infinite-mass boundary condition defines a scalar mismatch function. Candidate eigenvalues are identified through sign changes, refined by bracketing, and continued in magnetic field from previously resolved roots. A hybrid linear--logarithmic energy mesh is used near $E=0$ to retain sensitivity to LL$_0$-like branches. For the antidot, the exact confluent-hypergeometric secular equation, Eq.~\eqref{eq:antidotsecular}, is solved directly; no artificial outer radius is introduced.

No exact $E=0$ state is inserted by hand. When a previously resolved dot LL$_0$-like branch falls below direct numerical resolution, an asymptotic continuation may be retained only if it is explicitly flagged in the database. The $K'$ sector is generated from the exact relation in Eq.~\eqref{eq:valleysymmetry}. Both valleys are therefore stored explicitly and must not be multiplied by an additional valley degeneracy. Spin is not duplicated in the orbital files and enters all thermodynamic sums only through $g_s=2$.

The production level generators search a broader energy interval, $|E|\le0.400$~eV, and retain the states satisfying
\begin{equation}
 |E|\le0.300~\mathrm{eV}.
 \label{eq:productionEwindow}
\end{equation}
The thermodynamic calculations are consequently organized by an energy cutoff rather than by a fixed radial label. The stored integer $n_{\mathrm{local}}$ is a bookkeeping index obtained by ordering roots at fixed $(B,m)$; it is not a global radial quantum-number truncation.

\subsection{Spectral atlas versus thermodynamic production data}

The branch-resolved atlas in Fig.~\ref{fig:spectra} uses
\begin{equation}
 -10\le m\le10,\qquad n=\pm1,\pm2,\pm3,\pm4,
 \label{eq:appspectralcut}
\end{equation}
over $0.5\le B\le100$~T with $|E|\le0.6$~eV. This separate wide-field calculation is useful for displaying the global evolution toward Landau-like structure, but it is not used in any response sum.

All continuum thermodynamic results are instead obtained from production databases restricted to
\begin{equation}
 0.1~\mathrm T\le B\le5.0~\mathrm T .
 \label{eq:productionBrange}
\end{equation}
The fixed-field scans in Figs.~\ref{fig:CQmu}, \ref{fig:Cmumu}, and \ref{fig:Kelvin} are evaluated at $B=1$~T, while the field scans in Figs.~\ref{fig:CQB} and \ref{fig:CmuB} cover the interval in Eq.~\eqref{eq:productionBrange}. The numerical settings relevant to the response figures are summarized in Table~\ref{tab:numerics}.

\begin{table*}[t]
\caption{Numerical protocol used for the response figures. The lattice-dot size study is independent of the continuum Dirac production databases. For the finite continuum dot and ring, the $K$ and $K'$ angular-label ranges are listed separately because the latter is generated through the exact shifted valley relation, Eq.~\eqref{eq:valleysymmetry}. Both continuum valleys are stored explicitly; spin is not duplicated in the orbital databases, enters the charge and heat-capacity sums through $g_s=2$ before any area normalization, and cancels from the Kelvin ratio.}
\label{tab:numerics}
\centering
{\small
\setlength{\tabcolsep}{3pt}
\begin{tabular}{@{}p{0.07\textwidth}p{0.11\textwidth}p{0.13\textwidth}p{0.24\textwidth}p{0.35\textwidth}@{}}
\toprule
Figure & Observable & Magnetic field & Thermal parameters & Numerical state space \\
\midrule
Fig.~\ref{fig:CQmu} & $c_Q(\mu)$ & $B=1$~T & $T=5$~K, $0\le\mu\le250$~meV & dot/ring: $K$, $-9\le m\le6$; $K'$, $-10\le m\le5$. Antidot: $-99\le m\le99$; area normalization as in Sec.~\ref{sec:results}. \\
Fig.~\ref{fig:CQsize} & lattice-dot $C_Q(\mu)$ & $B=1$~T & $T=5$~K, $0\le\mu\le250$~meV & independent atomistic dots: {$\Nsz=10,30,50$} with {$r_{\Nsz}$}$\simeq4.31,12.83,21.35$~nm; raw capacitance in fF; eigenvalue-count convergence verified with $N_{\rm levels}=80,150,300$. \\
Fig.~\ref{fig:CQB} & $c_Q(B)$ & $0.1\le B\le5$~T & $T=5$~K, $\mu=100,150,200$~meV & dot/ring: same valley ranges, $\Delta B=10^{-4}$~T. Antidot: $-99\le m\le99$, $\Delta B=0.05$~T; field-dependent area normalization. \\
Fig.~\ref{fig:Cmumu} & $C_\mu(\mu)/(k_B\mathcal{A})$ & $B=1$~T & $T=5,20,35$~K, $0\le\mu\le250$~meV & same production state lists and normalization areas as Fig.~\ref{fig:CQmu}. \\
Fig.~\ref{fig:CmuB} & $C_\mu(B)/(k_B\mathcal{A})$ & $0.1\le B\le5$~T & $T=5$~K, $\mu=100,150,200$~meV & same production state spaces, field grids, and normalization areas as Fig.~\ref{fig:CQB}. \\
Fig.~\ref{fig:Kelvin} & $\sk(\mu)$ & $B=1$~T & $T=5$~K, $-250\le\mu\le250$~meV & same physical $B=1$~T production snapshots as Fig.~\ref{fig:CQmu}; spin cancels and no area normalization is required. \\
Fig.~\ref{fig:antidot_mconv} & antidot $c_Q(\mu)$ & $B=1$~T & $T=5$~K & cutoff test: $|m|_{\max}=20,50,75,99$; each curve divided by its corresponding $\mathcal{A}_{\rm eff}(1~{\rm T},|m|_{\max})$. \\
{Fig.~\ref{fig:latticeLandau}} & {lattice-dot $E_i(B)$} & {$0\le B\le100$~T; $0\le B\le5$~T} & {--} & {independent atomistic dots, $\Nsz=10,30,50$; $\Delta B=0.5,1,4$~T; $|E|\le0.4$~eV. Low-field panel: $\Nsz=50$, $\Delta B=0.1$~T, vs.\ continuum dot.} \\
{Fig.~\ref{fig:valley}} & {valley-resolved $E_i$, $\sk(\mu)$} & {$B=1$~T} & {$T=5$~K, $|\mu|\le150$~meV} & {dot/ring continuum levels with $|E|\le0.3$~eV; $K$ and $K'$ sums evaluated separately and together.} \\
\bottomrule
\end{tabular}}
\end{table*}

\subsection{Independent lattice-dot cross-check}

The size study in Figs.~\ref{fig:sizegeom} and \ref{fig:CQsize} is independent of the continuum production databases described below. It uses the same hexagonal graphene-flake family at {$\Nsz=10$, $30$, and $50$}, corresponding to effective radii {$r_{\Nsz}$}$\simeq4.31$, $12.83$, and $21.35$~nm. The {$\Nsz=10$} construction was first benchmarked against the reference dot geometry and magnetic-field dispersion of Ref.~\cite{ThomsenPedersen2017}. In the atomistic description, one $p_z$ orbital is retained per carbon site, so the Hamiltonian dimension equals the number of atomic sites in the corresponding finite flake. The quantum capacitance is evaluated from lattice eigenvalues near the Dirac point using the same Fermi-window kernel as Eq.~\eqref{eq:CQsum} at $B=1$~T and $T=5$~K.

Convergence with respect to the number of returned eigenvalues was checked using $N_{\rm levels}=80$, $150$, and $300$ while keeping the lattice geometry and the remaining numerical parameters fixed. A broad window $|E|\leq0.6$~eV was used as a spectral diagnostic; $N_{\rm levels}=80$ does not span that full interval. For the thermodynamically relevant convergence test, we instead used the conservative window $|E|\leq E_{\rm th}$ with $E_{\rm th}=|\mu|_{\max}+12\kb T_{\rm test}\simeq0.291$~eV, $|\mu|_{\max}=250$~meV, and $T_{\rm test}=40$~K. All three calculations contain the same 28 states inside this thermodynamic window {(test performed for the $\Nsz=30$ flake)}, and the resulting quantum-capacitance curves are numerically indistinguishable. The maximum relative difference between the $N_{\rm levels}=80$ and $300$ results is of order $10^{-11}\%$. The variation in Fig.~\ref{fig:CQsize} can therefore be attributed to geometric confinement rather than eigensolver truncation.

The lattice results are used only as an independent cross-check of the continuum dot energy scale. In particular, lattice eigenvalues are never appended to the continuum state lists, and the lattice calculation does not enter the ring, antidot, Kelvin, or heat-capacity results. Because the atomistic flake and circular infinite-mass dot have different microscopic boundaries, the comparison is intentionally made at the level of resonance onset, density, and chemical-potential window rather than by enforcing a one-to-one identification of individual eigenstates.

{To test the choice of armchair edges, Table~\ref{tab:edgetest} compares the armchair hexagons with circular lattice cuts of the same area, built with identical tight-binding parameters, and with the continuum infinite-mass dot whose radius equals the area-equivalent radius $r_{\rm eff}=[N_{\rm at}(\sqrt{3}a^2/4)/\pi]^{1/2}$ of each hexagon, where $N_{\rm at}$ is the number of atoms. This radius is smaller than the hexagonal radius $r_{\Nsz}$ quoted above by the hexagon-to-circle area factor $\sqrt{3\sqrt{3}/(2\pi)}\simeq0.91$, since it is defined by equating the flake area to that of a circular disk. The circular cuts are dominated by near-zero-energy edge states inside the would-be confinement gap, whereas the lowest levels of the armchair hexagons agree with the area-matched infinite-mass dot to within about 5\%.}

\begin{table*}[!htbp]
\caption{{Lowest energies at $B=1$~T for armchair hexagonal flakes, circular lattice cuts of the same area, and the area-matched continuum infinite-mass dot. Here $r_{\rm eff}$ denotes the area-equivalent circular radius defined in the text (distinct from the hexagonal radius $r_{\Nsz}$ in Fig.~\ref{fig:sizegeom}). For the circular cuts, the lower bounds equal the number of eigenvalues requested from the sparse solver, all of which lie below 5~meV.}}
\label{tab:edgetest}
\centering
{\small
\setlength{\tabcolsep}{3pt}
\begin{tabular}{@{}lccc@{}}
\toprule
 & $r_{\rm eff}$ (nm) & $\#\{|E|<5\,\text{meV}\}$ & lowest $|E|$ (meV)\\
\midrule
Hexagon, $\Nsz=30$ (16\,380 atoms) & 11.69 & 0 & 73.5, 79.2\\
Circular cut (16\,362 atoms) & 11.68 & $\geq36$ & $<10^{-3}$\\
Infinite-mass dot & 11.69 & 0 & 77.7, 83.9\\
\midrule
Hexagon, $\Nsz=50$ (45\,300 atoms) & 19.44 & 0 & 41.4, 50.8\\
Circular cut (45\,222 atoms) & 19.42 & $\geq60$ & $<10^{-3}$\\
Infinite-mass dot & 19.44 & 0 & 43.5, 53.9\\
\bottomrule
\end{tabular}}
\end{table*}

\subsection{Finite-geometry production databases}

The dot and ring were recalculated on a fine magnetic-field grid in order to resolve narrow response features. Their production databases span Eq.~\eqref{eq:productionBrange} with
\begin{equation}
 \Delta B=10^{-4}~\mathrm T,
 \label{eq:fineBgrid}
\end{equation}
corresponding to 49\,001 physical magnetic-field values after floating-point aliases at the anchor fields are consolidated. The directly resolved $K$-valley sector spans
\begin{equation}
 -9\le m\le6,
 \label{eq:finiteKmrange}
\end{equation}
whereas the $K'$ sector is generated from the exact valley relation in Eq.~\eqref{eq:valleysymmetry}. Because $E^{K'}_m(B)=-E^K_{m+1}(B)$, the stored $K'$ labels span
\begin{equation}
 -10\le m\le5.
 \label{eq:finiteKpmrange}
\end{equation}
Consequently, the combined $K+K'$ files contain angular labels over the overall interval $-10\le m\le6$, but this combined range must not be interpreted as an independently sampled cutoff applied identically to both valleys.  Equations~\eqref{eq:finiteKmrange} and \eqref{eq:finiteKpmrange} describe the angular labels actually present in the final retained databases; they do not, by themselves, specify an a priori symmetric angular cutoff for the finite geometries.  At a given magnetic field, some nominal angular channels may contain no root inside the retained window $|E|\le0.300$~eV, so the represented subset is determined by the stored energy-resolved state list.  Spin is not duplicated in either valley sector and enters the extensive response functions only through $g_s=2$.

The fine field grid is the basis for the millitesla-level peak positions quoted for the finite geometries in Sec.~\ref{subsec:CQB}. Because the thermodynamic sums are formed directly from the energy-resolved production files, no additional global radial-index cutoff is imposed when $\cq$, $\sk$, or $\cmu$ is evaluated. The integer $n_{\mathrm{local}}$ remains only a root-ordering label at fixed $(B,m)$, as stated above.

\subsection{Ideal-antidot production database}

The ideal antidot is considerably more expensive because the exterior domain admits many angular channels. Its production database covers the same physical field interval, $0.1\le B\le5$~T, but uses
\begin{equation}
 \Delta B=0.05~\mathrm T,
 \qquad
 -99\le m\le99.
 \label{eq:antidotproduction}
\end{equation}
After consolidation of floating-point copies of the same field value, the database contains 99 physical magnetic-field points. At a given $B$, not every nominal angular channel necessarily contributes a root inside the retained energy window in Eq.~\eqref{eq:productionEwindow}; the range in Eq.~\eqref{eq:antidotproduction} therefore specifies the angular search space, not a fixed degeneracy.

The coarser antidot field grid must be respected in the interpretation of Figs.~\ref{fig:CQB}(c) and \ref{fig:CmuB}(c). The plotted curves connect the calculated points only as guides to the eye, and an antidot resonance field should not be quoted with a precision finer than the $0.05$~T sampling. This is why, for example, the structure associated with the bulk reference $B_3\simeq2.53$~T is reported numerically near $2.55$~T.

\subsection{Fixed-field chemical-potential scans}

Figures~\ref{fig:CQmu}, \ref{fig:Cmumu}, and \ref{fig:Kelvin} are all evaluated from the same physical $B=1$~T production snapshots after consolidation of floating-point aliases.  Figure~\ref{fig:CQmu} uses $T=5$~K, Fig.~\ref{fig:Cmumu} uses $T=5$, 20, and 35~K, and Fig.~\ref{fig:Kelvin} uses $T=5$~K over the symmetric interval $-250\le\mu\le250$~meV.  This common field is essential for the moment-based comparison: the three observables act on exactly the same orbital spectrum.

For the largest displayed heat-capacity temperature, $T=35$~K, the $0.300$-eV storage window remains compatible with a conservative thermal margin above $\mu_{\max}=250$~meV:
\begin{equation}
 \mu_{\max}+12\kb(35~\mathrm K)
 \simeq286.2~\mathrm{meV}<300~\mathrm{meV}.
 \label{eq:thermalmargin}
\end{equation}
Thus the upper thermally relevant tail remains safely inside the retained positive-energy window.  The negative-energy side is treated symmetrically for the Kelvin scan.

At the nominal anchor field $B=1$~T, the production files can contain floating-point aliases of the same physical field value.  These copies must not be summed together.  All fixed-field results reported here use one canonical exact-$B$ snapshot; when an explicit \texttt{anchor\_root} copy is present, that snapshot is selected.  This prevents double counting of otherwise duplicated level sets.

\subsection{Magnetic-field scans and numerical resolution}

Figures~\ref{fig:CQB} and \ref{fig:CmuB} are evaluated only over $0.1\le B\le5$~T. At every stored field, the response is obtained by summing the corresponding energy-resolved levels; no separate low-energy root search or radial-index truncation is introduced at the thermodynamic stage. The different field resolutions of the finite and exterior geometries are therefore inherited directly by the plotted curves.

For the dot and ring, Eq.~\eqref{eq:fineBgrid} resolves the narrow structures needed for quantitative peak locations. For the antidot, the $0.05$~T spacing in Eq.~\eqref{eq:antidotproduction} is sufficient for the global spectral fingerprint and the comparison with Landau-like reference fields, but it does not resolve every thermally split doublet. Equation~\eqref{eq:deltaBlandau} contains an explicit $1/\mu$ factor at a given crossing field, but $B^\ast$ itself depends on the orbital and on $\mu$; no universal $1/\mu$ scaling is therefore assumed across different branches. Thermally split structures nevertheless become increasingly difficult to resolve on the fixed antidot mesh at large chemical potential, and a dedicated local refinement would be required before assigning quantitative doublet splittings in that regime.

\section{Antidot angular-cutoff dependence and area normalization}
\label{app:antidot}

The ideal antidot requires a different notion of numerical convergence from that of the finite dot and ring, because its graphene domain extends indefinitely beyond the circular hole. Increasing the angular-momentum cutoff therefore adds physical exterior channels rather than merely refining the numerical representation of a fixed finite domain. Consequently, the raw density of states, quantum capacitance $C_Q$, and heat capacity $C_\mu$ retain an extensive dependence on the exterior state space under consideration. The area normalization introduced in Sec.~\ref{sec:results} is designed to remove the leading contribution associated with the increasing represented area. Here $\mathcal{A}_{\rm eff}$ is an effective regularization tied to the guiding-center scale of the angular search domain; it is not a physical outer boundary and need not coincide with the exact spatial support of every retained state. Accordingly, the normalized antidot response is expected to remain cutoff-controlled rather than strictly cutoff-independent.

\begin{figure}[!htbp]
    \centering
    \includegraphics[width=0.90\columnwidth]{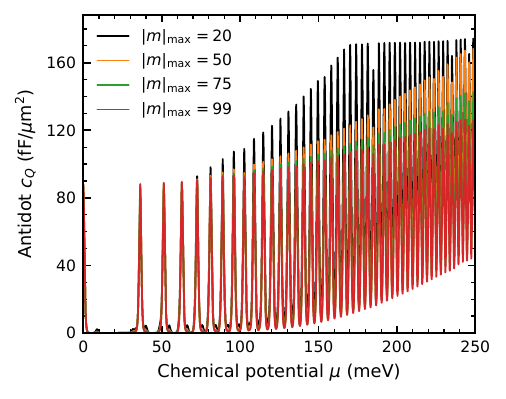}
    \caption{Angular-momentum-cutoff dependence of the normalized ideal-antidot quantum-capacitance density $c_Q=C_Q/\mathcal{A}_{\rm eff}$ at $B=1$~T and $T=5$~K. The curves correspond to $|m|_{\max}=20$, 50, 75, and 99, and each is divided by its corresponding cutoff-dependent effective area $\mathcal{A}_{\rm eff}(1~{\rm T},|m|_{\max})$. The dominant resonance positions remain closely aligned and the curves nearly collapse over the low- and intermediate-chemical-potential regions, showing that the normalization removes most of the leading extensive state-count dependence. A systematic residual separation emerges at larger $\mu$, demonstrating that the area-normalized antidot response remains cutoff-controlled rather than strictly cutoff-independent. The production antidot calculation uses the full angular search interval $-99\leq m\leq99$.}
    \label{fig:antidot_mconv}
\end{figure}

The production antidot calculation uses the angular search interval $-99\leq m\leq99$. To quantify the remaining cutoff dependence, Fig.~\ref{fig:antidot_mconv} evaluates the normalized quantum-capacitance density $c_Q=C_Q/\mathcal{A}_{\rm eff}$ at $B=1$~T and $T=5$~K for the representative cutoffs $M=|m|_{\max}=20$, 50, 75, and 99. Each curve is normalized using its own effective exterior area,
\begin{equation}
\mathcal{A}_{\rm eff}(1~{\rm T},M)=\pi\left[2M\ell_B^2(1~{\rm T})-R_1^2\right],
\label{eq:antidot_cutoff_area}
\end{equation}
which gives approximately $0.0824$, $0.2065$, $0.3099$, and $0.4091~\mu{\rm m}^2$ for $M=20$, 50, 75, and 99, respectively. After selecting a single physical $B=1$~T snapshot, the corresponding $K+K'$ orbital counts inside $|E|\leq0.300$~eV are 10\,232, 21\,907, 29\,245, and 34\,833 before spin is included through $g_s=2$.

The comparison in Fig.~\ref{fig:antidot_mconv} shows that the area normalization removes most of the strong extensive growth observed in the raw quantum capacitance. The dominant resonance positions remain closely aligned throughout the displayed chemical-potential interval, and the normalized curves nearly collapse over the low- and intermediate-$\mu$ regions. This behavior demonstrates that a substantial part of the raw cutoff dependence arises simply from the increased exterior area that is included when additional angular-momentum channels are included.

The collapse is not exact. At higher chemical potential, the normalized curves separate progressively, with the smaller angular cutoffs yielding higher capacitance densities. This residual dependence indicates that the additional channels admitted at larger $M$ do not contribute spectral weight in exact proportion to the corresponding increase in $\mathcal{A}_{\rm eff}$ throughout the entire retained energy window. The effect becomes most visible where the exterior spectrum is dense, and many angular-momentum channels contribute simultaneously. The appropriate numerical conclusion is therefore not strict convergence with respect to $M$, but rather a substantial reduction of the leading extensive cutoff dependence. The normalized antidot response should consequently be interpreted as an intensive, cutoff-controlled quantity whose dominant resonance positions and spectral organization are more robust than its absolute amplitude.

The same distinction is relevant for the field-dependent antidot responses in Figs.~\ref{fig:CQB}(c) and \ref{fig:CmuB}(c). There, the normalization area varies with magnetic field according to $\mathcal{A}_{\rm eff}(B,M)$ because $\ell_B^2\propto B^{-1}$. At low field, a fixed angular-momentum interval represents a substantially larger exterior graphene area than at high field. Dividing by this field-dependent area therefore suppresses the large low-field amplitudes of the raw extensive responses while preserving the underlying field positions and organization of the spectral structures. This behavior is a direct consequence of converting an exterior extensive response into an areal density and should not be interpreted as a displacement of the underlying orbital-crossing fields.

The Kelvin ratio differs because the same exterior-state multiplicity appears in both $\Mn_1$ and $\Mn_0$. For the dominant structure near $\mu=21.1$~meV, the calculated values are $2045.97$, $2046.87$, $2047.62$, and $2048.34~\mu$V/K for $|m|_{\max}=20$, 50, 75, and 99, respectively. By comparison, the underlying raw quantum capacitance at charge neutrality changes from approximately $6.71$ to $36.09$~fF over the same cutoff sequence. The Kelvin feature is therefore substantially less sensitive to the represented exterior state space than the raw extensive susceptibilities. This relative stability is consistent with the partial cancellation of state multiplicity in the ratio $\Mn_1/\Mn_0$, although strict cutoff independence is not assumed, particularly in spectral windows where $\Mn_0$ becomes exponentially small.

\FloatBarrier

{%
\section{Magnetic spectra of the atomistic flakes}
\label{app:latticeLandau}

Figure~\ref{fig:latticeLandau} shows the magnetic-field spectra of the three atomistic flakes of Fig.~\ref{fig:sizegeom}, computed with the same tight-binding Hamiltonian as in Sec.~\ref{subsec:sizeCQ}. The dashed curves are the bulk Landau levels, Eq.~\eqref{eq:LL}, evaluated with the lattice Fermi velocity $v_{\mathrm F}=3ta/(2\sqrt{3}\hbar)\simeq0.98\times10^{6}$~m/s. The crossover from confinement to Landau quantization is controlled by the ratio $r_{\Nsz}/\ell_B$, where $\ell_B\simeq25.66/\sqrt{B[\mathrm{T}]}$~nm. For $\Nsz=10$, this ratio remains below 1.7 up to 100~T, and the spectrum stays confinement dominated: the lowest twofold level at $\pm223$~meV merely splits linearly with field, its lower member reaching $\pm132$~meV at 100~T. For $\Nsz=30$ and $50$, by contrast, states condense onto $E=0$ and bunch along the $N=\pm1$ Landau branches once $r_{\Nsz}/\ell_B\gtrsim2.5$; the first state enters the window $|E|<20$~meV at $B\simeq26$ and $8$~T, respectively. Beyond this point, the number of LL$_0$-like states grows linearly with $B$ [Fig.~\ref{fig:latticeLandau}(e)], reaching 10 ($\Nsz=30$) and 38 ($\Nsz=50$) states with $|E|<20$~meV at 100~T. These numbers remain below the bulk flux count $2\mathcal{A}/(2\pi\ell_B^2)$ because states lying within about $\ell_B$ of the boundary form the dispersive edge branches between Landau levels. This sequence is the lattice counterpart of the crossover shown for the continuum dot in Fig.~\ref{fig:spectra}(c,d).

Over the field range of the thermodynamic calculations, the size-matched $\Nsz=50$ flake remains in the confinement regime ($r_{\Nsz}/\ell_B\le1.9$), and its lowest levels follow those of the continuum dot [Fig.~\ref{fig:latticeLandau}(d)]. At $B=1$, $3$, and $5$~T, the two lowest positive levels of the flake are 41.40/50.78, 32.67/60.20, and 24.90/55.42~meV, compared with 41.98/52.67, 32.33/64.11, and 23.96/55.84~meV for the continuum dot with $R_2=20$~nm. In both descriptions, the twofold level at $B=0$ (46.04~meV in the lattice) splits linearly with field. In the continuum model, this splitting is the $K/K'$ asymmetry of Eq.~\eqref{eq:valleysymmetry}, with the lower branch belonging to $K'$ and the upper one to $K$. Higher levels differ, as expected from the different microscopic boundaries.

\begin{figure*}[!htbp]
    \centering
    \includegraphics[width=0.65\textwidth]{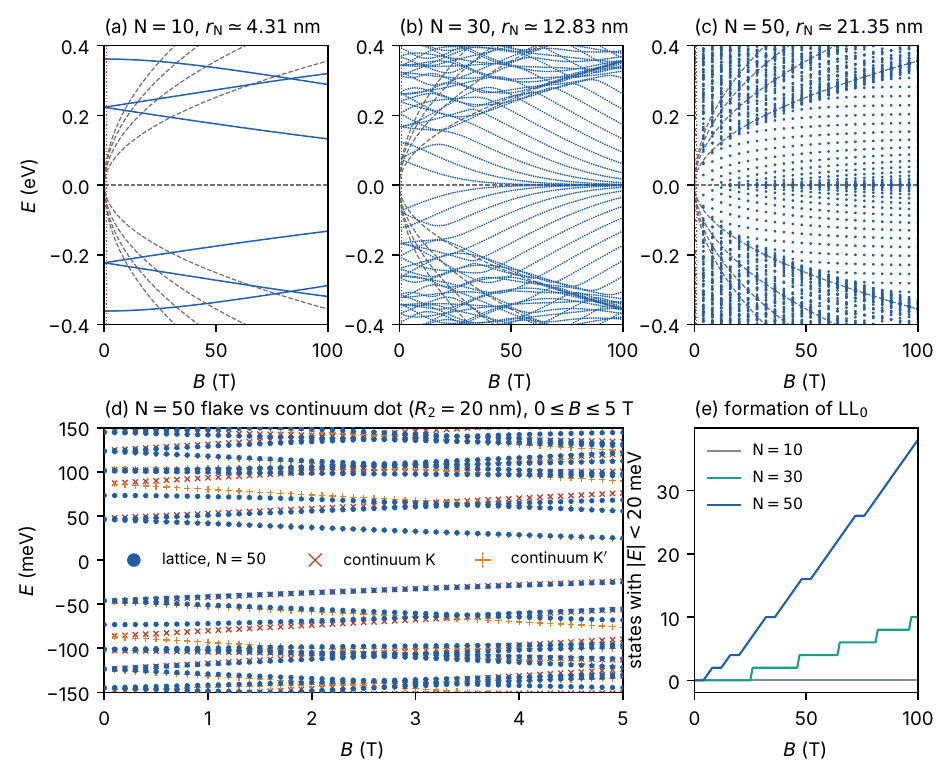}
    \caption{{Magnetic spectra of the armchair hexagonal flakes of Fig.~\ref{fig:sizegeom}. (a)--(c) Eigenvalues with $|E|\leq0.4$~eV for $0\leq B\leq100$~T and $\Nsz=10$, $30$, and $50$, computed with field steps of 0.5, 1, and 4~T, respectively. Dashed curves are the bulk graphene Landau levels $N=0,\pm1,\dots,\pm4$; the dotted vertical line marks $B=1$~T, the field used in Fig.~\ref{fig:CQsize}. (d) Low-field comparison between the $\Nsz=50$ flake (dots) and the continuum infinite-mass dot of radius $R_2=20$~nm (crosses: $K$; plus signs: $K'$) for $0\leq B\leq5$~T. (e) Number of lattice states with $|E|<20$~meV as a function of $B$, tracking the formation of the zero-energy Landau level.}}
    \label{fig:latticeLandau}
\end{figure*}

\section{Valley-resolved Kelvin response}
\label{app:valley}

Figure~\ref{fig:valley} resolves the Kelvin response of the dot and the ring into valley contributions at $B=1$~T, using the same production levels as Fig.~\ref{fig:Kelvin}. Panels (a,b) show the $K$ and $K'$ levels within $|E|\leq150$~meV as functions of the angular label $m$ and make the mirror relation of Eq.~\eqref{eq:valleysymmetry} explicit. Panels (c,d) compare the Kelvin thermopower evaluated with the $K$ levels alone, with the $K'$ levels alone, and with both valleys. Throughout the gap, the single-valley responses are large and of opposite sign, and they vanish at $\mu=\pm5.34$~meV (dot) and $\pm2.61$~meV (ring), the midpoints of the corresponding single-valley gaps. Only their sum satisfies $\sk(-\mu)=-\sk(\mu)$. The even moments, in turn, obey $\Mn_{0,2}^{K'}(\mu)=\Mn_{0,2}^{K}(-\mu)$, so the valley-summed $\cq$ and $\cmu$ are symmetric under $\mu\to-\mu$ even though the individual valley contributions are not.

\begin{figure*}[!htbp]
    \centering
    \includegraphics[width=0.65\textwidth]{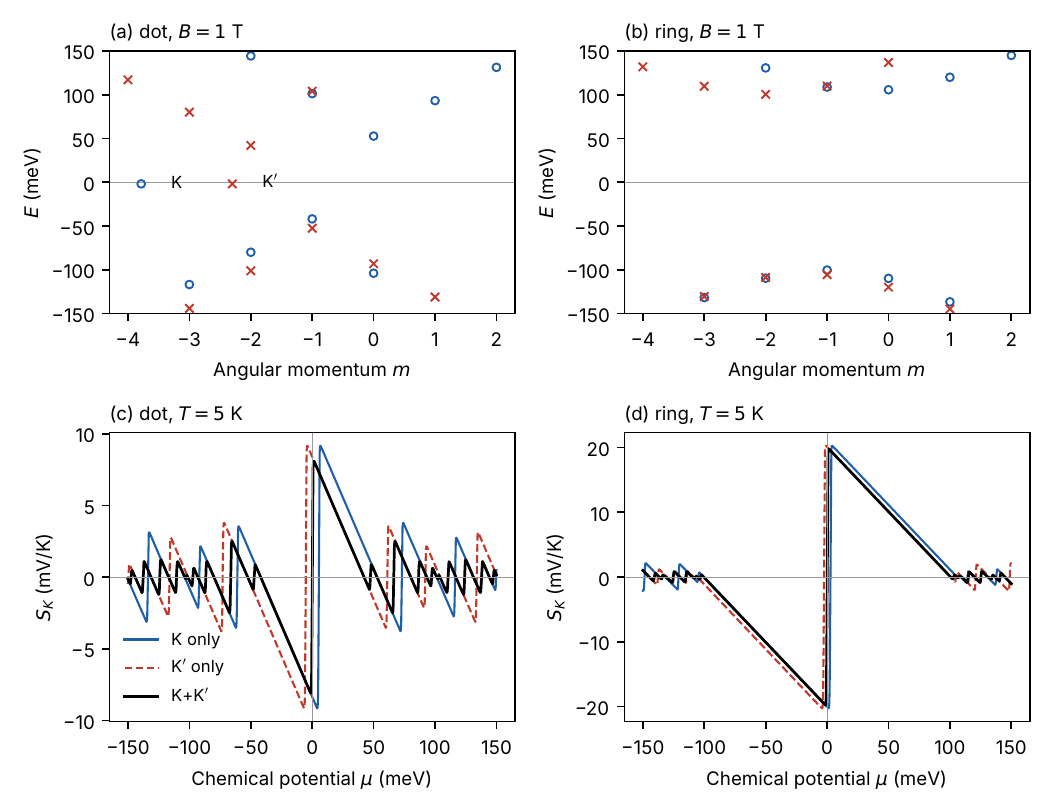}
    \caption{{Valley-resolved spectra and Kelvin thermopower at $B=1$~T. (a,b) $K$ (circles) and $K'$ (crosses) levels of the dot ($R_2=20$~nm) and the ring ($R_1=10$~nm, $R_2=20$~nm) as functions of the angular label $m$, illustrating $E^{K'}_m=-E^{K}_{m+1}$. (c,d) $\sk$ at $T=5$~K computed from the $K$ levels only (solid blue), the $K'$ levels only (dashed red), and both valleys (black). The total response vanishes at $\mu=0$ through valley compensation, whereas each single-valley response changes sign at the midpoint of its own asymmetric gap.}}
    \label{fig:valley}
\end{figure*}
}
\FloatBarrier

%

\end{document}